\documentclass[journal,9pt]{IEEEtran}

\usepackage{longtable}
\usepackage{array}
\newcolumntype{L}[1]{>{\raggedright\arraybackslash}p{#1}}

\usepackage[most]{tcolorbox}
\definecolor{oqblue}{RGB}{0,84,147}
\newcommand{\dtag}[1]{\tcbox[on line, boxsep=0pt, boxrule=0pt, arc=2pt,
  left=2.5pt, right=2.5pt, top=1.5pt, bottom=1.5pt,
  colback=oqblue, coltext=white, fontupper=\bfseries\scriptsize]{#1}}
\newtcolorbox{oqbox}[1][Outstanding Questions]{
  enhanced, before skip=12pt, after skip=6pt,
  colback=oqblue!6, colframe=oqblue, boxrule=0.9pt, arc=3pt,
  left=4pt, right=4pt, top=8pt, bottom=3pt,
  attach boxed title to top center={yshift=-2.5mm},
  boxed title style={colback=oqblue, colframe=oqblue, arc=2pt, boxrule=0pt,
                     left=6pt, right=6pt, top=1pt, bottom=1pt},
  title={#1}, coltitle=white, fonttitle=\bfseries\footnotesize,
  fontupper=\footnotesize,
  drop fuzzy shadow=oqblue!45
}

\newtcolorbox{keyqbox}{
  enhanced, colback=oqblue!6, colframe=oqblue, boxrule=0.8pt, arc=3pt,
  left=5pt, right=5pt, top=3pt, bottom=3pt,
  halign=center, fontupper=\small\itshape
}

\usepackage{rotating}
\usepackage{booktabs}
\usepackage{tabularx}
\usepackage[table]{xcolor}
\usepackage{pdflscape}
\usepackage{amssymb}
\usepackage{balance}
\usepackage{ifthen}
\usepackage{multirow}
\usepackage{amsmath}
\usepackage{afterpage}
\usepackage{graphicx}
\setkeys{Gin}{draft=false}
\usepackage{caption}
\usepackage{subcaption}
\usepackage{amsmath,amssymb,amsfonts}
\usepackage{algorithm}
\usepackage{algorithmic}
\usepackage{cite}
\usepackage[hidelinks]{hyperref}
\usepackage{enumitem}
\usepackage{amsthm}
\usepackage{pifont}
\usepackage{float}
\usepackage{tikz}
\usetikzlibrary{shapes.geometric, arrows.meta, positioning}
\usetikzlibrary{trees}

\title{Preserving Clinical Features: A Critical Review of Biomedical Signal Denoising}

\author{ 
Khalid~Ibrahim,~\IEEEmembership{Member,~IEEE},
Aysha~Almeree,
Abdalla~Elganbihy, 
Mohammed~Alkrunz, 
Rizwan~Qureshi, ~\IEEEmembership{Senior Member,~IEEE}

\thanks{Khalid Ibrahim is  with the Department of Electrical and Electronic Engineering, Istanbul Aydin University, Turkiye. (khalidibrahim@aydin.edu.tr)}
\thanks{Aysha Almeree is  with the Department of Electrical and Electronic Engineering, Istanbul Aydin University, Turkiye. (aysha.almeree@gmail.com )}
\thanks{Abdalla Elganbihy is  with the Department of Electrical and Electronic Engineering, Istanbul Aydin University, Turkiye. (a.ganbihey@gmail.com)}
\thanks{Mohammed Alkrunz is  with the Department of Electrical and Electronic Engineering, Istanbul Aydin University, Turkiye. (mohammedalkrunz@aydin.edu.tr)}

\thanks{Rizwan~Qureshi is with Massachusetts General Hospital, Harvard Medical School, Boston, MA, USA (engr.rizwanqureshi786@gmail.com)}
}

\begin{document}

\maketitle
\begin{abstract}

Accurate denoising of biomedical signals is a fundamental prerequisite for reliable clinical diagnosis and analysis. Electrocardiogram (ECG) and Electroencephalogram (EEG) signals are particularly challenging to denoise due to their inherently non-stationary nature, where diagnostic features and noise sources occupy overlapping time-frequency regions. This review presents a critical review and practical analysis of denoising methods for ECG and EEG signals, organized through a framework of eight fundamental trade-offs (T1–T8) and four clinical scenarios (S1–S4)—ambulatory ECG, ICU EEG monitoring, sleep studies, and offline diagnostic analysis—from which we derive seven critical insights (I1–I7) and seven future research directions (D1–D7). We trace the algorithmic evolution from classical wavelet-based methods through adaptive and hybrid approaches to modern deep learning architectures, evaluating each through the lens of clinical utility rather than SNR alone. Our analysis reveals that no single method universally outperforms others; the optimal choice depends on the clinical scenario and the trade-offs it prioritizes. Hybrid wavelet-deep learning frameworks are the most promising direction, but their advantage has rarely been tested under matched conditions, and real-time deployment, standardized benchmarking, and task-level evaluation remain unresolved challenges. This review serves as both a technical reference and a practical decision-support tool for researchers, clinicians, and engineers working on biomedical signal processing, wearable health monitoring, and clinical decision support systems.

\end{abstract}

\section{Introduction}

In clinical settings, noise in a biomedical signal is not merely a technical nuisance; it can directly compromise interpretation \cite{Satija2018SQA, Lu2024HRV, Li2026DLbrain}. A corrupted ECG segment may lead to a false diagnosis or obscure subtle waveform abnormalities, while an artifact-contaminated EEG may mask transient events relevant to neurological diagnosis \cite{Chatterjee2020, jia2024preprocessing}. Among the most diagnostically important physiological signals are the electrocardiogram (ECG) and electroencephalogram (EEG). The ECG reflects the electrical activity of the heart, yet internal and external noise sources can distort its waveform and hinder accurate cardiac assessment \cite{Elouaham2024}. EEG recordings are similarly vulnerable to contamination from eye blinks, eye movements, muscle activity, and other artifacts that degrade neurological analysis and brain-computer interface (BCI) performance \cite{Grobbelaar2022, raj2025comprehensive}. These challenges make denoising a common and often essential preprocessing step across both signals.

\afterpage{%
\begin{table*}[!t]
\centering
\caption{Comparison of the present review with existing surveys on biomedical signal denoising.}
\label{tab:comparison}
\scriptsize
\renewcommand{\arraystretch}{1.15}
\setlength{\tabcolsep}{3.5pt}
\rowcolors{2}{gray!12}{white}
\begin{tabular}{>{\raggedright\arraybackslash}p{3.6cm} *{9}{>{\centering\arraybackslash}p{1.3cm}}}
\toprule
\textbf{Review} &
\textbf{ECG} &
\textbf{EEG} &
\textbf{Hybrid Tax.} &
\textbf{Diag. Feat. Pres.} &
\textbf{Param. Sel. w/o GT} &
\textbf{Real-Time Deploy.} &
\textbf{Org.\ by Clinical Scenario} &
\textbf{Discusses Trade-offs} &
\textbf{Unified Dec. Matrix} \\
\midrule
Satija et al.~\cite{Satija2018SQA}
& \checkmark &  &  &  &  & \checkmark &  &  &  \\

Lu et al.~\cite{Lu2024HRV}
& \checkmark &  &  & \checkmark &  &  &  & \checkmark &  \\

Li et al.~\cite{Li2026DLbrain}
&  & \checkmark &  &  &  &  & \checkmark & \checkmark &  \\

Chatterjee et al.~\cite{Chatterjee2020}
& \checkmark &  &  & \checkmark &  &  &  &  &  \\

Jia et al.~\cite{jia2024preprocessing}
& \checkmark &  &  & \checkmark &  & \checkmark &  & \checkmark &  \\

Grobbelaar et al.~\cite{Grobbelaar2022}
&  & \checkmark & \checkmark &  &  & \checkmark &  & \checkmark &  \\

Raj et al.~\cite{raj2025comprehensive}
&  & \checkmark &  &  & \checkmark & \checkmark &  & \checkmark &  \\

Tripathi et al.~\cite{tripathi2022review}
& \checkmark &  &  & \checkmark &  & \checkmark &  & \checkmark &  \\

Chaddad et al.~\cite{Chaddad2023}
&  & \checkmark &  &  &  &  &  &  &  \\

Roy et al.~\cite{Roy2021}
&  & \checkmark & \checkmark &  &  & \checkmark &  & \checkmark &  \\

Jiang et al.~\cite{jiang2019removal}
&  & \checkmark & \checkmark &  &  & \checkmark &  & \checkmark &  \\

Wasimuddin et al.~\cite{Was20}
& \checkmark &  &  &  &  & \checkmark &  & \checkmark &  \\

Mumtaz et al.~\cite{Mum21}
&  & \checkmark &  &  &  & \checkmark &  & \checkmark &  \\

van der Bijl et al.~\cite{Bij22}
& \checkmark &  &  &  &  & \checkmark &  & \checkmark &  \\

Arpaia et al.~\cite{Arp25}
&  & \checkmark &  &  & \checkmark & \checkmark &  & \checkmark &  \\

\textbf{Present Review}
& \checkmark & \checkmark & \checkmark & \checkmark & \checkmark & \checkmark & \checkmark & \checkmark & \checkmark \\
\bottomrule
\end{tabular}

\vspace{1.5mm}
\begin{minipage}{0.98\textwidth}
\scriptsize
\end{minipage}
\end{table*}
}

Consider a patient with suspected myocardial ischemia. A denoising algorithm that aggressively removes baseline wander may inadvertently flatten the ST-segment elevation—the very feature that signals acute coronary syndrome. The resulting ECG appears cleaner but clinically misleading, potentially delaying life-saving intervention. This is not a hypothetical concern: the high-pass filtering used against baseline wander shifts the ST level more as the cut-off frequency and QRS area grow \cite{Schmid2017}, inappropriate bandwidth limits reduce physicians' ability to recognize left bundle branch block from QRS morphology \cite{Zhao2026LBBB}, and an adaptive wavelet filter that kept a high overall correlation with the clean ECG reproduced its P-wave points poorly \cite{Ata24b}. For learned denoisers, such feature-level effects are rarely measured at all. Such examples underscore the central thesis of this review: denoising must be evaluated not by noise suppression alone, but by whether diagnostically meaningful features survive the process.

Over the past three decades, the biomedical signal processing community has developed a vast and diverse array of denoising methods for ECG and EEG applications. These range from classical filters \cite{Chatterjee2020} and wavelet-based approaches \cite{Grobbelaar2022, Daqrouq2025} to adaptive statistical techniques \cite{Dora2022, Zhang2025} and, more recently, deep learning architectures \cite{raj2025comprehensive, Terada2025, Chiang2019, Yin23}. Each family has demonstrated strengths under specific conditions, yet no single method consistently outperforms others across all noise types, signal characteristics, or clinical contexts. This proliferation of methods, while reflecting active research, creates a practical challenge for clinicians, biomedical engineers, and application developers: given a specific clinical scenario, which denoising method should be selected?

Existing review papers have addressed biomedical signal denoising from various perspectives. Grobbelaar et al. \cite{Grobbelaar2022} focused specifically on wavelet-based EEG artifact removal, while Raj et al. \cite{raj2025comprehensive} provided a comprehensive survey of deep learning for EEG signal processing. Jia et al. \cite{jia2024preprocessing} examined preprocessing techniques for ECG and magnetocardiogram signals. Chatterjee et al. \cite{Chatterjee2020} reviewed ECG noise removal with emphasis on clinical impact, and Tripathi et al. \cite{tripathi2022review} presented a broad ECG denoising survey including hybrid taxonomies. Other reviews have addressed EEG artifact removal with hybrid frameworks \cite{Roy2021}, and online, real-time artifact removal \cite{jiang2019removal}. Complementary surveys cover EEG artifact-removal guidelines \cite{Uriguen2015}, wavelet filters for EEG artifacts \cite{Daud2022}, and EEG processing for diagnosis and monitoring \cite{Amer2023}. Within IEEE Reviews in Biomedical Engineering, Satija et al. \cite{Satija2018SQA} reviewed ECG signal quality assessment and called for lightweight noise analysis on resource-constrained wearable devices, Lu et al. \cite{Lu2024HRV} examined how measurement noise, missing data, and processing choices change heart rate variability indices, and Li et al. \cite{Li2026DLbrain} reviewed deep learning for EEG-based neurological diagnosis, treating noise reduction as one preprocessing step. Table~\ref{tab:comparison} summarizes the scope and coverage of these existing surveys alongside the present review.

Despite the breadth of existing surveys, three challenges remain unaddressed in a unified manner. Most reviews organize content by algorithmic family rather than by clinical context, so no framework links denoising methods to specific clinical applications \cite{Grobbelaar2022, raj2025comprehensive}. The trade-off between noise suppression and feature preservation, where methods that maximize SNR can distort the features on which diagnosis depends, is acknowledged but not operationalized as a decision criterion, and feature-level evidence is rarely reported, particularly for learned denoisers \cite{Zhao2026LBBB, Ata24b}. Comparative evidence is scattered across method-specific studies and rarely states what was actually evaluated, leaving practitioners without a traceable, scenario-level guide to method selection \cite{Grobbelaar2022, raj2025comprehensive}.

\begin{figure*}[!t]
    \centering
  \includegraphics[width=\textwidth,draft=false]{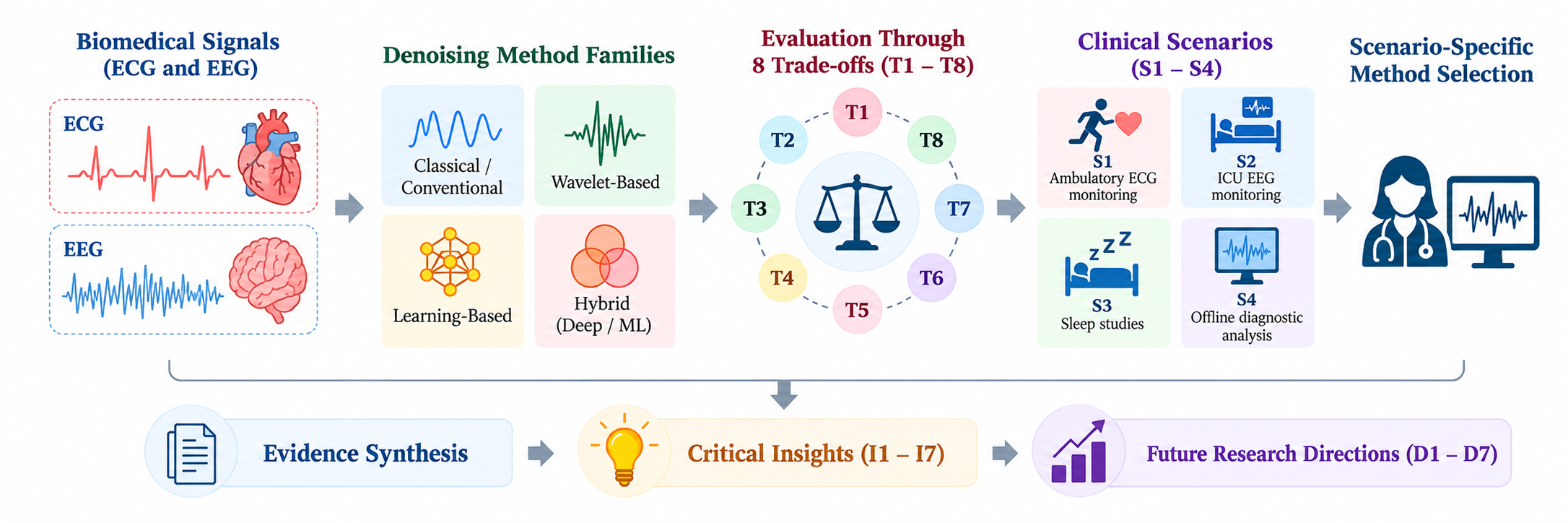}
    \caption{Conceptual framework of the present review, linking biomedical signal denoising method families to the eight trade-offs (T1--T8), four clinical scenarios (S1--S4), scenario-specific method selection, critical insights (I1--I7), and future research directions (D1--D7).}
    \label{fig:review_framework}
\end{figure*}

To address these gaps, this review provides a decision-support framework built on four clinical scenarios (S1--S4) and eight trade-offs (T1--T8), organized around the question below.
\begin{keyqbox}
Given my clinical scenario, which method should I choose, and why?
\end{keyqbox}
Fig.~\ref{fig:review_framework} summarizes the conceptual framework of this review, linking the principal biomedical signal denoising method families to the eight trade-offs (T1--T8), the four clinical scenarios (S1--S4), and scenario-specific method selection, followed by the critical insights and future research directions derived from the reviewed evidence.

The contributions of this review are fourfold:

\begin{itemize}

    \item \textbf{A scenario-driven taxonomy (S1–S4).} Unlike existing surveys that organize content by algorithmic family \cite{Grobbelaar2022, raj2025comprehensive}, we structure the review around four distinct clinical scenarios: ambulatory ECG (S1), ICU EEG monitoring (S2), sleep studies (S3), and offline diagnostic analysis (S4). For each scenario, we identify the dominant noise types, computational constraints, and performance requirements, and map the reviewed methods to the scenario(s) for which they are best suited. This directly addresses the first critical challenge—the absence of a framework connecting methods to clinical applications.

    \item \textbf{A framework of eight fundamental trade-offs (T1–T8).} We formalize the competing objectives that determine method suitability: SNR versus morphology preservation (T1), specificity versus generalization (T2), offline quality versus real-time feasibility (T3), supervision versus reference-free adaptation (T4), correction versus data retention (T5), benchmark performance versus real-world robustness (T6), task-agnostic fidelity versus task-specific utility (T7), and automation versus interpretability and safety (T8). This framework operationalizes the SNR-morphology trade-off (T2) and provides a structured lens for comparing methods across clinically relevant dimensions.

   \item \textbf{A unified decision matrix.} We synthesize the comparative analysis into a single, at-a-glance reference (Table~\ref{tab:unified_decision_matrix}) that identifies which methods are best suited for each scenario based on their trade-off profiles and states what the cited studies actually evaluated. It complements the scenario taxonomy by translating technical method characteristics into practical clinical recommendations.

    \item \textbf{A critical synthesis and forward-looking roadmap (I1--I7, D1--D7).} We distill the evidence into seven critical insights (I1--I7) on method selection, the SNR--morphology trade-off, real-time deployment, benchmarking, and task-level evaluation. Building on them, we pose seven open research questions (D1--D7) in an Outstanding Questions box, covering benchmarking, real-time deployment, task-level evaluation, self-supervision, explainability, multi-modal denoising, and personalization.
\end{itemize}

The remainder of this review is organized as follows:
Section \ref{subsec:review_methodology} describes the review methodology. Section \ref{Preliminaries} establishes the fundamental background, including signal characteristics, clinical feature preservation, and the eight-trade-off framework. Section \ref{sec:clinical_scenarios} defines the four clinical scenarios (S1–S4) and their denoising requirements. Section \ref{sec:classical} reviews classical filtering, decomposition, and source-separation methods, and Section \ref{sec:wavelet} reviews wavelet-based denoising methods. Section \ref{sec:learning_based} reviews deep learning architectures. Section \ref{sec:hybrid_dl} examines hybrid frameworks. Section \ref{comparison} presents a comparative analysis mapping methods to scenarios via trade-offs (T1–T8), and Section \ref{sec:insights} distills seven critical insights (I1–I7), practical recommendations, and the limitations of this review. Section \ref{sec:conclusion} concludes with seven future directions (D1–D7) and concluding remarks.

\section{Preliminaries}\label{Preliminaries}

\subsection{Review Methodology}\label{subsec:review_methodology}
This review is a critical, framework-driven synthesis. Literature was identified through searches of IEEE Xplore, PubMed, Scopus, and Web of Science using modality, method, and application terms (e.g., ``ECG'' AND ``denoising''; ``EEG'' AND ``artifact removal''; wavelet, convolutional neural network, generative adversarial network, diffusion model, transformer), supplemented by backward and forward citation tracking of key surveys. Studies were included if they addressed ECG or EEG denoising with quantitative or qualitative evaluation and were written in English; studies on other modalities, on feature extraction alone, or without methodological detail were excluded. Peer-reviewed work was preferred, and a few preprints were included. Benchmark datasets, reviews, and clinical standards were included where they supplied evaluation protocols or comparative evidence. The trade-off framework (T1--T8) and scenario taxonomy (S1--S4) were derived inductively from recurring tensions in the literature, and the trade-offs are formalized as a multi-objective problem. We restrict the scope to ECG and EEG, which dominate the denoising literature because of their non-invasive acquisition and their clinical relevance to cardiovascular disease, epilepsy, and sleep disorders.

 \subsection{Biomedical Signal Fundamentals}
The ECG records the heart's electrical activity through surface electrodes and comprises the P wave (atrial depolarization), the QRS complex (ventricular depolarization), and the T wave (ventricular repolarization). The PR interval, QRS duration, and QT interval derived from these components are routinely used to diagnose arrhythmias, heart failure, and myocardial infarction \cite{jaya2025advances}, so preserving their amplitude, morphology, and timing is a strict clinical requirement \cite{Elouaham2024}. The EEG records scalp potentials with high temporal resolution \cite{Grobbelaar2022} and is analyzed mainly in the delta (0.5--4~Hz), theta (4--8~Hz), alpha (8--13~Hz), beta (13--30~Hz), and gamma ($>30$~Hz) bands, which serve as markers for epilepsy, sleep disorders, and dementia and underpin BCI applications \cite{Grobbelaar2022}.

Both signals are also inherently non-stationary: their frequency content and amplitude change continuously over time \cite{Kumar2021, Grobbelaar2022}. In the ECG this appears as beat-to-beat variability driven by respiration and autonomic regulation, and in the EEG as transient bursts and oscillations produced by rapid shifts between brain states \cite{Daqrouq2025}. Methods that assume stationarity therefore cannot capture them, which motivates time-frequency analysis that localizes events in both time and frequency \cite{jaya2025advances}.

 \subsection{Clinical Feature Preservation} \label{subsec:clinical_features}
Denoising must preserve the structures on which diagnosis depends. In the ECG, these are the P wave, QRS complex, and T wave and the PR, QRS, and QT intervals derived from them \cite{Elouaham2024, jia2024preprocessing}. QRS morphology is vulnerable to aggressive thresholding and filtering because electromyographic (EMG) noise overlaps its spectrum \cite{Ata24b, Elouaham2024}. Small ST-segment deviations signal ischemia but share the low-frequency range of baseline wander, so aggressive baseline removal directly risks diagnostic accuracy \cite{Elouaham2024, jia2024preprocessing}. Interval measurements also require accurate timing, which phase-distorting or non-linear operations can corrupt even when amplitude is preserved \cite{jia2024preprocessing, Chatterjee2020}, and the irregular beats that indicate arrhythmia must not be smoothed away \cite{Chatterjee2020}. In the EEG, the features to protect are the delta, theta, alpha, beta, and gamma band powers, which muscle artifacts overlap in the beta and gamma bands \cite{Grobbelaar2022, raj2025comprehensive}, and transient events such as epileptiform spikes and sleep spindles, which artifacts can mimic or mask and over-smoothing can erase \cite{Kul22b, raj2025comprehensive}. Inter-channel phase relationships must additionally be preserved in multi-channel methods, an aspect rarely evaluated \cite{Grobbelaar2022}. Throughout this review, methods are therefore judged by whether these features survive denoising, not by SNR improvement alone.

\subsection{Trade-off Framework}\label{subsec:tradeoffs}

The selection of a denoising method for ECG or EEG is a multi-objective problem rather than a search for the largest possible SNR improvement. A method must suppress contamination while preserving morphology, temporal events, spectral structure, and downstream clinical utility under realistic computational and recording constraints. These objectives often conflict, so denoising methods should be compared on a Pareto basis rather than ranked by a single metric.

Let $\mathcal{M}$ denote the set of candidate denoising methods. A method $m \in \mathcal{M}$ with parameters $\boldsymbol{\theta}_m \in \mathbb{R}^{p_m}$ produces the denoised output $\hat{\mathbf{s}} = \mathcal{D}_{m,\boldsymbol{\theta}_m}(\mathbf{x})$, where $\mathbf{x} = \mathbf{s} + \boldsymbol{\eta}$ is the observed noisy signal, $\mathbf{s}$ is the unknown clean signal, and $\boldsymbol{\eta}$ represents the aggregate noise. To make generalization explicit, expectations are taken over a distribution $\mathcal{Q}$ of recording conditions (subjects, devices, noise types, and pathologies). The selection problem is

\begin{equation}
\begin{aligned}
\min_{m \in \mathcal{M}_{\mathrm{adm}},\, \boldsymbol{\theta}_m} \quad &
\begin{bmatrix}
\mathbb{E}_{\mathcal{Q}}\!\left[ \| \mathcal{D}_{m,\boldsymbol{\theta}_m}(\mathbf{x}) - \mathbf{s} \|_2^2 \right] \\[4pt]
\mathbb{E}_{\mathcal{Q}}\!\left[\sum_{j=1}^{J} \omega_j \, \delta_j\!\left(\mathcal{D}_{m,\boldsymbol{\theta}_m}(\mathbf{x}), \mathbf{s}\right)\right] \\[4pt]
1 - \mathbb{E}_{\mathcal{Q}}\!\left[\mathcal{A}\!\left(\mathcal{D}_{m,\boldsymbol{\theta}_m}(\mathbf{x})\right)\right] \\[4pt]
\max_{q \in \mathcal{Q}} \mathcal{R}_q(m,\boldsymbol{\theta}_m) - \min_{q \in \mathcal{Q}} \mathcal{R}_q(m,\boldsymbol{\theta}_m) \\[4pt]
\tau(m), \;\; \mu(m), \;\; \varepsilon(m)
\end{bmatrix} \\
\text{s.t.} \quad &
\kappa\!\left(\mathcal{D}_{m,\boldsymbol{\theta}_m}(\mathbf{x}), \mathbf{s}\right) \geq \alpha_1, \\[2pt]
& \rho\!\left(\mathbf{x}, \mathcal{D}_{m,\boldsymbol{\theta}_m}(\mathbf{x})\right) \geq \alpha_2, \\[2pt]
& \iota(m) \geq \alpha_3
\end{aligned}
\label{eq:multiobjective_full}
\end{equation}

\begin{figure*}[!t]
    \centering
    \includegraphics[width=0.75\textwidth]{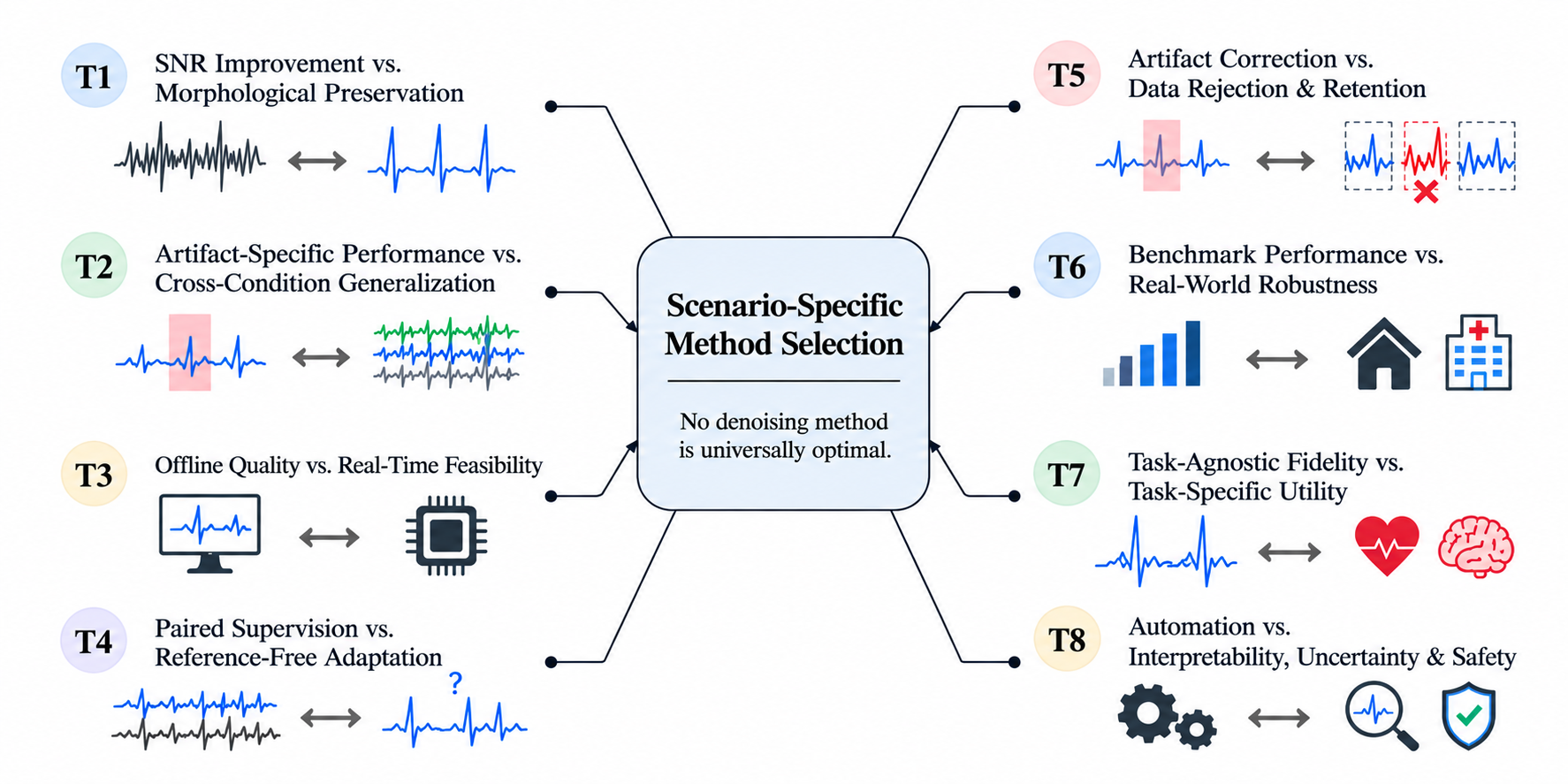}
    \caption{Visual overview of the eight fundamental trade-offs (T1--T8) governing scenario-specific method selection in biomedical signal denoising.}
    \label{fig:tradeoff_framework}
\end{figure*}

The objectives are, in order: reconstruction error; morphological distortion, where $\delta_j$ is the error in the $j$-th clinical feature and $\omega_j$ its clinical weight; downstream task loss, where $\mathcal{A}$ is diagnostic accuracy; the spread of a performance measure $\mathcal{R}_q$ across recording conditions $q$, which penalizes methods that work only under the training distribution; and the computational costs latency $\tau$, memory $\mu$, and energy $\varepsilon$. The constraints require feature preservation $\kappa$ above $\alpha_1$, data retention $\rho$ above $\alpha_2$ to prevent excessive epoch rejection, and interpretability $\iota$ above $\alpha_3$ for clinical safety. Scenarios without clean references restrict the search to the admissible set $\mathcal{M}_{\mathrm{adm}} \subseteq \mathcal{M}$ of methods that need no paired reference. Figure~\ref{fig:tradeoff_framework} summarizes the eight fundamental trade-offs that govern scenario-specific denoising method selection.

\paragraph*{T1: SNR Improvement versus Morphological Preservation}
Aggressive noise suppression can increase SNR while distorting diagnostically relevant features such as QRS morphology, ST-segment displacement, or epileptiform spikes. Correlation and SNR may remain high even when a filter distorts a small diagnostic wave, because these metrics are dominated by the larger portions of the ECG waveform \cite{Ata24b}; for the ST segment, the shift caused by high-pass filtering grows with the QRS area \cite{Schmid2017}. In EEG, an algorithm that removes ocular or muscular activity may also attenuate low-frequency neural responses or high-frequency oscillations. Therefore, fidelity metrics should be paired with fiducial-point errors, spectral preservation, ERP or event-related measures, and visual or expert assessment.

\paragraph*{T2: Artifact-Specific Performance versus Cross-Condition Generalization}
A method optimized for one artifact—such as white Gaussian noise or baseline wander—may perform poorly when the recording contains EMG, electrode motion, power-line interference, or several simultaneous contaminants. Conversely, a broadly trained model may suppress a range of artifacts but provide less precise correction for any individual source. This distinction is important because real ECG and EEG recordings rarely contain isolated, perfectly characterized noise. Evaluation should therefore include unseen noise types, mixtures of artifacts, different subjects and devices, and recordings with different signal amplitudes and pathologies \cite{Zha20,Arp25}.

\paragraph*{T3: Offline Quality versus Real-Time Feasibility}
Offline methods can use long temporal windows, bidirectional filtering, future samples, iterative optimization, and computationally expensive source separation. These advantages are unavailable in causal wearable, bedside, or implantable systems. Real-time methods must additionally satisfy constraints on latency, memory, power consumption, and numerical stability. This is particularly relevant for wearable EEG, where ICA performance can degrade with low channel counts and where ASR or deep-learning methods may require careful parameter calibration \cite{Arp25}. A denoising method should therefore report not only signal-quality gains but also latency, throughput, model size, memory use, and whether it is causal.

\paragraph*{T4: Paired Supervision versus Reference-Free Adaptation}
Supervised models can learn a direct mapping from noisy to clean signals, but they require paired data or a credible clean target. Such targets are difficult to obtain for clinical EEG and ECG; semi-synthetic benchmarks also inherit the assumptions used to create the contamination and the reference signal \cite{Zha20,Swe12}. Unsupervised and self-supervised methods reduce the dependence on paired references, but they must distinguish unusual physiological events from artifacts and may learn dataset-specific notions of normality \cite{SabaSadiya2021}. The choice is therefore not simply between accuracy and convenience: it determines what kinds of pathology and noise the method can safely handle.

\paragraph*{T5: Artifact Correction versus Data Rejection and Retention}
Removing a contaminated epoch or channel can protect a downstream analysis from severe artifacts, but excessive rejection reduces data quantity and may bias the retained sample toward easier recordings. Reconstruction-based correction preserves continuity but risks hallucinating or over-smoothing physiological features. This distinction is especially important for EEG, where aggressive blink correction can remove neural activity together with the artifact, while conservative correction leaves residual contamination \cite{Rob20}. In wearable recordings, the evaluation should report both artifact reduction and the fraction of data retained, rather than treating complete removal as the only desirable outcome.

\paragraph*{T6: Benchmark Performance versus Real-World Robustness}
High scores on synthetic or semi-synthetic data do not establish robustness to non-additive electrode motion, changing impedance, device-specific interference, or mixtures of artifacts. The validity of a benchmark depends on how closely its contamination model and clean reference represent the deployment setting \cite{Swe12}. External validation on independent subjects, devices, sites, noise conditions, and pathological recordings is therefore essential. For ECG denoising, paired recordings with and without motion allow realistic noise to be extracted and re-applied for standardized algorithm testing \cite{Sul24}. For EEG, wearable studies further show that movement conditions and channel count can change the preferred denoising strategy \cite{Arp25}.

\paragraph*{T7: Task-Agnostic Fidelity versus Task-Specific Utility}
A denoised waveform that appears closer to a reference is not necessarily more useful for diagnosis, event detection, classification, or source analysis. ECG denoising should be tested with tasks such as R-peak detection, rhythm classification, interval estimation, or ischemia assessment; EEG denoising should be evaluated through ERP effects, seizure or event detection, connectivity, or BCI decoding. Viewing raw and denoised ECGs together improved clinicians' rhythm interpretation \cite{Mck24}, whereas ICA-based EEG artifact removal produced little or no improvement in deep-network decoding and occasionally reduced it \cite{Kan24}. The relevant objective is therefore preservation or improvement of the intended task, not merely reduction of residual noise.

\paragraph*{T8: Automation versus Interpretability, Uncertainty, and Safety}
Automated pipelines improve reproducibility and reduce operator burden, but highly adaptive or deep-learning systems can make it difficult to determine which signal components were removed or reconstructed. This is risky when the model encounters a rare rhythm, an unusual ERP, or a noise pattern absent from training. Quality scores, uncertainty estimates, artifact masks, and paired raw–denoised visualization can provide safeguards. Continuous signal-quality scoring and auxiliary-sensor information are particularly useful when the recording environment is changing, because they allow the system to indicate when its output is unreliable rather than forcing a binary clean or noisy decision \cite{Nah21}. In clinical deployment, abstention or flagging an uncertain segment may be safer than producing an apparently clean but incorrect reconstruction.

Throughout Sections~\ref{sec:classical}--\ref{sec:hybrid_dl}, a method is credited with strength on T1 only when the cited study reports feature-level evidence (fiducial, interval, ST, spike, or band-power errors, or expert review); where only signal-level metrics (SNR, RMSE, PRD, CC) are available, the corresponding statement is qualified accordingly.

\section{Clinical Scenarios and Their Requirements}
\label{sec:clinical_scenarios}
Denoising requirements depend strongly on the clinical setting: a method suited to retrospective interpretation may be unsuitable for a wearable or intensive-care alarm. This section defines four representative scenarios (ambulatory ECG, ICU EEG monitoring, sleep studies, and offline diagnostic analysis) and their requirements, which frame the comparative analysis in Section~\ref{comparison}.

\begin{table*}[t]
\centering
\caption{Clinical scenarios and their denoising requirements for ECG and EEG applications.}
\label{tab:clinical_scenario_requirements}
\footnotesize
\renewcommand{\arraystretch}{1.2}
\begin{tabularx}{\textwidth}{>{\raggedright\arraybackslash}p{0.11\textwidth} >{\raggedright\arraybackslash}X >{\raggedright\arraybackslash}X >{\raggedright\arraybackslash}X >{\raggedright\arraybackslash}X >{\centering\arraybackslash}p{0.07\textwidth}}
\toprule
\textbf{Scenario} & \textbf{Clinical purpose} & \textbf{Dominant artifacts} & \textbf{Must preserve} & \textbf{Processing constraints} & \textbf{Priority trade-offs} \\
\midrule
\textbf{S1} Ambulatory ECG & Intermittent arrhythmia and ischemia detection & Motion, EMG, baseline wander, impedance changes & QRS, R-peak timing, rhythm; ST where available & Causal, low power, on-device; per-segment quality index & T3, T2, T4 \\
\addlinespace
\textbf{S2} ICU EEG & Non-convulsive seizures, ischemia, sedation & Muscle, movement, ventilators, pumps, electrical equipment & Epileptiform discharges, periodic patterns, background & Continuous, near-real-time; reviewed against raw EEG & T1, T5, T8 \\
\addlinespace
\textbf{S3} Sleep studies & Sleep staging; apnea and arousal events & EOG/EMG, cardiac artifact, electrode movement & Spindles, K-complexes, REM eye movements, cross-channel timing & Overnight, multi-channel; limit epoch rejection & T1, T4, T5 \\
\addlinespace
\textbf{S4} Offline diagnosis & Retrospective diagnosis and research & Subtle features altered despite high fidelity scores & ST, P waves, intervals; ERPs, spectra, spikes & Latency secondary; transparent, reproducible & T1, T6, T7 \\
\bottomrule
\end{tabularx}
\end{table*}

\subsection{Ambulatory ECG (Wearable)}
\label{subsec:ambulatory_ecg}

Ambulatory ECG systems record cardiac activity during daily life for 24 hours to several weeks, detecting intermittent events that a short clinical ECG may miss—paroxysmal atrial fibrillation, tachyarrhythmia and bradyarrhythmia, premature beats, syncope-related rhythm changes, and selected ischemic events \cite{San20,Steinberg2017}—while exposing the signal to posture changes, walking, exercise, electrode displacement, perspiration, and variable electrode-skin impedance.

The central requirement is therefore not maximum noise suppression but preservation of QRS complexes, R-peak timing, rhythm irregularity, and—where supported—P- and T-wave morphology and ST-segment information. Motion artifacts can mimic QRS complexes and generate false arrhythmia alarms, whereas rejecting all low-quality segments can cause intermittent arrhythmias to be missed \cite{Hal21b}; ambulatory denoising should therefore be coupled with a signal-quality index or uncertainty estimate that distinguishes trustworthy cleaned segments from those flagged for review.

Because wearable systems operate under battery, memory, and communication constraints, processing is often required near the sensor or on a low-power device, favoring causal adaptive filters, lightweight wavelet or decomposition methods, motion-aware algorithms, and efficient neural networks over expensive offline pipelines.
Keeping the processing on the device has practical benefits. The wearable does not have to wait for a cloud server, and it can keep cleaning the signal when the network drops out. It also avoids streaming raw ECG continuously over a wireless link, which can be deliberately jammed \cite{Ibrahim2023Mitigating,Ibrahim2024GameTheoretic,Ibrahim2021CoverFire}.
Validation should include realistic activity conditions and report QRS sensitivity, positive predictive value, false-alarm rate, rhythm-detection performance, data-retention rate, latency, and energy or memory rather than SNR alone. From the trade-off framework (Section~\ref{subsec:tradeoffs}), ambulatory ECG prioritizes \textbf{T3} (real-time feasibility), \textbf{T2} (generalization across motion/EMG noise), and \textbf{T4} (unsupervised adaptation, as clean references are unavailable); morphology preservation (T1) remains a requirement but ranks below these three because rhythm monitoring depends first on reliable QRS detection under motion.

\subsection{ICU EEG Monitoring}
\label{subsec:icu_eeg}

Continuous EEG in the ICU detects non-convulsive seizures and status epilepticus, monitors treatment response, assesses cerebral ischemia, characterizes encephalopathy, guides sedation, and supports neurological prognostication \cite{Alkhachroum2022,Bit24,Sha22b}. Unlike routine EEG, ICU monitoring commonly extends beyond 24 hours and generates large data volumes; automated displays and quantitative EEG can reduce review time, but processed EEG remains an adjunct rather than a replacement for raw review \cite{Ganguly2022}, and periodic and rhythmic patterns, classified with standardized critical care EEG terminology, independently predict seizures and status epilepticus, so denoising must leave them visible \cite{Snider2023}.

ICU EEG contains artifacts from ventilators, infusion pumps, bed movement, electrode displacement, muscle activity, myoclonus, and electrical equipment. The primary requirement is selective artifact reduction without removing epileptiform discharges, periodic patterns, rhythmic activity, or meaningful background changes. This distinction matters because quantitative artifact reduction improves epileptiform-discharge detection when continuous EMG dominates but may be ineffective for brief myoclonus-related artifacts \cite{Kul22b}; a single denoising setting is therefore unlikely to be optimal for all ICU patients.

ICU-oriented methods should support rapid or near-real-time processing, tolerate changing artifact statistics, and provide interpretable artifact masks or quality indicators, with outputs reviewed alongside the raw trace, video, and clinical context. Useful validation measures include seizure and epileptiform-pattern sensitivity and specificity, inter-rater agreement, false-alarm rate, latency to detection, preservation of background features, and the proportion of data requiring manual review; excessive smoothing or automatic rejection is undesirable, as it may hide brief ictal events or create gaps when the patient is most unstable. From the trade-off framework, ICU EEG prioritizes \textbf{T1} (preservation of spikes and patterns), \textbf{T5} (data retention over rejection), and \textbf{T8} (interpretability and safety).

\subsection{Sleep Studies}
\label{subsec:sleep_studies}

Sleep studies, or polysomnography, combine EEG, EOG, EMG, ECG, respiratory signals, and oxygenation measures to score sleep stages and identify disorders such as obstructive sleep apnea, insomnia, narcolepsy, and abnormal nocturnal movements \cite{Fau19}. Signals are typically scored in 30-second epochs, but many clinically relevant events occur within or across adjacent epochs, so denoising must preserve both local transients and temporal continuity.

For EEG, the relevant information includes delta, theta, alpha, and beta activity, sleep spindles, K-complexes, and stage transitions; EOG identifies slow eye movements and REM-related rapid eye movements, while EMG distinguishes wakefulness from REM-related muscle atonia. ECG contributes heart rate and heart-rate variability, and its contamination of EEG should not be removed in a way that alters the timing of genuine cardiac or autonomic events. Multi-modal sleep-staging studies show that combining EEG, EOG, and EMG improves overall staging accuracy over single modalities \cite{Sat24,Tas25}.

The main requirement is preservation of cross-channel timing and modality-specific features: filtering should remove power-line and high-frequency interference while retaining sleep-relevant low-frequency activity and short-lived spindles or K-complexes. Excessive epoch rejection can bias sleep architecture estimates by selectively removing noisy periods, so systems should report both signal quality and the fraction of usable epochs. Validation should include stage-wise sensitivity and F1 score, transition consistency, spindle and arousal detection, respiratory-event sensitivity, and robustness to subject-independent recordings. From the trade-off framework, sleep studies prioritize \textbf{T1} (preservation of spindles and transients), \textbf{T4} (unsupervised operation, as clean references are unavailable), and \textbf{T5} (retaining data to avoid biasing sleep architecture).

\subsection{Offline Diagnostic Analysis}
\label{subsec:offline_diagnostic}

Offline diagnostic analysis includes retrospective ECG interpretation, EEG review, waveform delineation, research analysis, and confirmation of automated findings. Because data are processed after acquisition, latency and power are less restrictive than in ambulatory or ICU systems, permitting longer temporal context, bidirectional filtering, iterative optimization, expert-guided correction, and computationally demanding source-separation or deep-learning methods.

The primary requirement is preservation of clinically meaningful morphology and temporal structure. In ECG, small ST-segment changes, P-wave abnormalities, QRS amplitudes, and interval measurements can be more important than global reconstruction fidelity; high-pass filtering for baseline wander shifts the ST segment more as the cut-off frequency and QRS area grow \cite{Schmid2017}. In EEG, offline preprocessing must preserve oscillatory activity, ERPs, ERSPs, epileptiform discharges, and other features used in the intended analysis, and different pipelines can produce significantly different low-frequency spectra, blink residuals, and event-related results even when their global outputs appear similar \cite{Rob20, Hu23}.

Offline denoising should therefore be transparent and reversible where possible, keeping the raw signal, denoised signal, artifact estimate, processing parameters, and quality indicators available for audit. Expert review is particularly important for signals that will support diagnosis: in ECG, presenting raw and denoised traces together improves interpretive accuracy, confidence, and the proportion of recordings considered diagnosable \cite{Mck24}; for EEG, downstream task performance should also be checked because visible artifact reduction does not guarantee improved decoding or scientific validity \cite{Kan24}. The preferred offline method is consequently the one that provides the best clinically relevant preservation and traceability, not necessarily the highest numerical denoising score. From the trade-off framework, offline analysis prioritizes \textbf{T1} (morphological preservation), \textbf{T6} (real-world robustness), and \textbf{T7} (task-specific utility).

The four scenarios (S1–S4) were selected because they span the principal dimensions along which denoising requirements differ: recording environment (ambulatory, critical care, sleep laboratory, or retrospective), processing constraint (real-time on a resource-constrained device or offline with abundant computation), and clinical objective (continuous monitoring and alarm generation, retrospective diagnosis, sleep staging, or research analysis). Each imposes a distinct priority profile across the eight trade-offs, as stated at the end of each subsection. These scenarios are representative rather than exhaustive—pediatric ECG, fetal ECG, ambulatory EEG, and BCI applications impose distinct requirements and could be treated separately—but they capture the axes of variation that matter most in practice. Some methods, such as SWT and EWT, are suitable across multiple scenarios because they balance morphology preservation with moderate computational cost, while others, such as diffusion models, are suitable only for offline analysis because of their computational demands; this overlap is reflected in the mapping in Section~\ref{comparison}. Each scenario is operationalized through specific validation requirements—motion artifact datasets for ambulatory ECG, the TUH EEG Corpus for ICU EEG, Sleep-EDF and ISRUC-Sleep for sleep studies, and cross-dataset validation with expert review for offline analysis—listed in Section~\ref{subsec:datasets} and in the unified decision matrix (Table~\ref{tab:unified_decision_matrix}).

\subsection{Datasets and Their Relationship to Clinical Scenarios and Trade-offs}\label{subsec:datasets}

Dataset selection should follow the intended application. The mapping between datasets and clinical scenarios is as follows:

\begin{itemize}
\item \textbf{Ambulatory ECG:} MIT-BIH Noise Stress Test \cite{Moo92} for controlled noise, PhysioNet/CinC 2017 \cite{Cli17} for realistic wearable conditions, SimEMG \cite{Ata23} for EMG-specific validation, and BUT QDB \cite{Nemcova2020BUTQDB} for 24-h wearable ECG with expert quality labels.
\item \textbf{ICU EEG Monitoring:} TUH EEG Corpus \cite{Obe16} for clinical variability and TUH EEG Artifact Corpus \cite{Hamid2020TUAR} for annotated artifacts; EEGdenoiseNet \cite{Zha20} only for preliminary single-channel benchmarking.
\item \textbf{Sleep Studies:} Sleep-EDF \cite{Kemp2000,Fau19} and ISRUC-Sleep \cite{Sat24} for multimodal, epoch-based evaluation, supplemented by related PSG datasets \cite{Yil19,Pha21b}.
\item \textbf{Offline Diagnostic Analysis:} MIT-BIH Arrhythmia \cite{Moo01} as the classical benchmark and PTB-XL \cite{Wag20} for large-scale diagnostic validation.
\end{itemize}

No single dataset covers the full range of artifacts, subjects, devices, and clinical tasks. A reliable study should therefore combine at least one reference-based dataset with one independent real-world clinical dataset: controlled datasets with clean references measure signal fidelity (T1), heterogeneous clinical datasets test generalization (T2) and real-world robustness (T6), and datasets with clinical annotations, such as PTB-XL diagnostic labels or scored sleep stages, allow task-level evaluation (T7).
\section{Classical Filtering, Decomposition, and Source-Separation Methods}
\label{sec:classical}

With the scenarios, their requirements, and their validation datasets defined, the following sections review the denoising methods themselves, beginning with classical techniques. Before wavelet and learning-based methods, ECG and EEG denoising relied on linear and adaptive filters, data-driven decompositions, and blind source separation, still the default in clinical devices and the baselines for newer methods \cite{Uriguen2015, Chatterjee2020}. Fixed high-pass, low-pass, and notch filters are causal, cheap, and transparent, and the AHA recommendations set bandwidths that preserve diagnostic information such as the ST segment \cite{Kligfield2007}, but they cannot separate noise that overlaps the signal spectrum. Adaptive noise cancellation subtracts interference estimated from a correlated reference with an LMS or RLS filter \cite{Widrow1975}, as applied in ECG to power-line interference, baseline wander, and muscle noise \cite{Thakor1991}; in EEG, EOG regression removes ocular artifacts \cite{Gratton1983, Croft2000} but also the neural activity in the reference.

EMD decomposes a signal into intrinsic mode functions without a predefined basis \cite{Huang1998}, and CEEMDAN and VMD improve completeness and mode separation \cite{Tor11, Dra14}; all depend on stopping criteria and mode numbers and lack causal implementations.

For multichannel EEG, ICA separates the recording into independent components so that ocular, muscular, and cardiac components can be removed before back-projection \cite{Jung2000}, with automated labelling by ICLabel \cite{PionTonachini2019}. It needs enough channels, approximately stationary mixing, and correct component classification; misclassification removes neural signal, and ICA-based cleaning does not reliably improve downstream decoding or statistical sensitivity \cite{Kan24, Del22}.

Artifact subspace reconstruction (ASR) reconstructs sliding-window principal components whose variance exceeds a calibration-based threshold; it has been applied in real time to wearable dry EEG \cite{Mullen2015}, with parameters evaluated for multichannel recordings \cite{Chang2020ASR}. Pipeline choices matter: too little or too much preprocessing biases spectral and connectivity estimates \cite{Hu23}, and for ERP significance only high-pass filtering and bad-channel interpolation helped consistently \cite{Del22}. With few channels, single-channel wavelet correction is a low-cost alternative \cite{Dora21}, and in the ICU, quantitative artifact reduction improved inter-rater agreement on epileptiform discharges when EMG dominated \cite{Kul22b}.

\paragraph{Remarks} Classical methods are strongest on real-time feasibility (T3) and interpretability (T8) because their operations are explicit and auditable. Adaptive filtering and regression need a reference channel (T4), source separation needs multichannel recordings and calibration, and fixed-assumption methods generalize poorly to artifacts that overlap the signal spectrum (T2). New methods should be compared against at least one of them.

\section{Wavelet Denoising Frameworks}
\label{sec:wavelet}

The wavelet transform represents signals in both time and frequency, which suits non-stationary ECG and EEG \cite{Grobbelaar2022}. This section reviews fundamental, adaptive, stationary and hybrid, and metaheuristic-optimized wavelet methods against the trade-offs (T1–T8, Section~\ref{subsec:tradeoffs}) and clinical scenarios (Section~\ref{sec:clinical_scenarios}).

\subsection{Fundamentals and Classical Thresholding}
\label{subsec:wavelet_fundamentals}

The wavelet denoising pipeline decomposes the noisy signal into sub-bands, thresholds noise-dominated coefficients, and reconstructs with the inverse transform \cite{Grobbelaar2022}. Hard thresholding zeroes Discrete Wavelet Transform (DWT) coefficients below a threshold $\lambda$, soft thresholding also shrinks the rest by $\lambda$, and the universal threshold is $\lambda = \hat{\sigma}\sqrt{2\ln N}$, with $\hat{\sigma}$ the noise standard deviation and $N$ the signal length \cite{Donoho1995}.

Classical DWT thresholding is efficient and well understood, suiting offline analysis and low-power real-time processing, but a fixed threshold handles stationary, Gaussian-like noise better than non-stationary EMG and motion artifacts \cite{Chatterjee2020}. It is strong on cost (T3) but weak on generalization (T2) and real-world robustness (T6), so it is best used as a baseline or where stationary noise dominates.

SpcShrink avoids a static threshold by updating it iteratively at each level from a statistical significance test; it beat VisuShrink, SureShrink, and BayesShrink in SNR in most simulations, at low cost (T3) and without a clean reference (T4) \cite{bayer2019iterative}. Yu et al. \cite{Yu2024} derive the threshold from the normalized autocorrelation for real-time wearable ECG, improving baseline wander, electrode motion, and muscle artifact. Iterative Filtering with the Lifting Wavelet Transform (LWT) efficiently removes power-line interference and baseline wander but is untested on other noise \cite{Malik2023}.

Sahoo et al. \cite{sahoo2024optimal} choose the wavelet automatically as the one that maximizes the sparsity of the detail coefficients, without ground truth (T4); it was validated only on electron spin resonance signals, so its effect on ECG and EEG morphology (T1) is untested.

\subsection{Adaptive Wavelet Design and Empirical Transforms}
\label{subsec:adaptive_wavelet}

The Empirical Wavelet Transform (EWT) builds a signal-specific filter bank from contiguous spectral bands with smooth transitions; it outperformed DWT-ADTF in SNR and RMSE on ECG \cite{Elouaham2024} and has been extended to EEG and motion artifacts \cite{Zhao2024, Nayak2024}. It adapts to different noise types (T2) without a clean reference (T4) at moderate cost (T3). The Modified Scaled Adaptive Daqrouq Wavelet (MSADW) adapts its shape in real time but reports no denoising metrics or runtime, so it remains exploratory \cite{Daqrouq2025}.

\subsection{Stationary and Hybrid Wavelet Frameworks}
\label{subsec:stationary_hybrid_wavelet}

The Stationary Wavelet Transform (SWT) omits DWT downsampling, making it shift-invariant and reducing pseudo-Gibbs artifacts \cite{Kumar2021}. For ECG, SWT outperformed DWT, EMD, and Fourier methods across PLI, baseline wander, motion, and EMG noise \cite{Kumar2021}, SWT-domain total-variation denoising reached output SNRs of 13.23–53.61~dB \cite{Madan2022}, and SWT with template matching improved R-peak sensitivity on dry-electrode wearable ECG \cite{Raggi2025}. Shift invariance should help preserve waveform shape (T1), though most studies report signal-level metrics, at higher memory and cost than DWT (T3).

Wavelet Quantile Normalization (WQN) corrects transient artifacts in single-channel EEG by mapping the wavelet-coefficient distribution of an artifacted interval onto that of a preceding clean segment, $\hat{W}^{art} = F_{ref}^{-1}(F_{art}(W^{art}))$, where $F_{art}$ is the empirical cumulative distribution of the artifacted coefficients and $F_{ref}^{-1}$ the reference quantile function \cite{Dora2022}. It targets online monitoring (T3), corrects rather than rejects intervals (T5), and needs an adjacent clean interval rather than a paired target (T4); it was evaluated on EEGdenoiseNet, semi-simulated and motion-artifact recordings, and an anesthesia recording \cite{Dora2022, Dora21}, with no reported runtime or ICU and sleep cohorts.

Hybrid wavelet methods add complementary techniques: DWT with Non-Local Means \cite{Singh2017}, multi-scale wavelets with a median filter \cite{Pal2024}, EWT with the Teager–Kaiser Energy Operator for cardiac artifact in sleep EEG \cite{Ranjan2022}, and VMD whose noisy modes, identified by detrended fluctuation analysis, are shrunk in the SWT domain \cite{Kozhamkulova2024}. EMD-based hybrids threshold or filter the intrinsic mode functions, with EEMD averaging decompositions of noise-perturbed copies; EEMD with Local Means filtering outperformed EMD, DWT, and SWT combinations \cite{Sraitih2021}. These hybrids pair the selectivity of decomposition (T1) with unsupervised operation (T4), but report signal-level metrics, add cost (T3), and risk mode mixing.

\subsection{Metaheuristic-Optimized Wavelet Methods}
\label{subsec:metaheuristic_wavelet}

Metaheuristics search the parameter space automatically, but the reviewed implementations score candidates against PRD or MSE and so still need a clean or simulated reference during tuning (T4) \cite{Azzouz2024, Alyasseri2020}. Particle Swarm Optimization (PSO) tuning of wavelet thresholds (PSO-WT) reached 27.47~dB SNR for 60~Hz PLI from a 10~dB input \cite{Azzouz2024}, and among five metaheuristics for EEG the Flower Pollination Algorithm performed best \cite{Alyasseri2020}. They are computationally intensive (T3) and lack feature-level evaluation (T1).

\begin{table*}[t]
\centering
\caption{Summary of wavelet denoising methods, candidate clinical scenarios (S1--S4, Table~\ref{tab:clinical_scenario_requirements}), and trade-off profiles. T1 entries are design strengths: most cited studies report only signal-level metrics (Section~\ref{subsec:tradeoffs}); -- = none listed.}
\label{tab:wavelet_scenario_mapping}
\footnotesize
\renewcommand{\arraystretch}{1.15}
\begin{tabularx}{\textwidth}{>{\raggedright\arraybackslash}p{0.27\textwidth} >{\raggedright\arraybackslash}p{0.10\textwidth} >{\raggedright\arraybackslash}X >{\raggedright\arraybackslash}p{0.24\textwidth}}
\toprule
\textbf{Method} & \textbf{Scenario} & \textbf{Strengths} & \textbf{Limitations} \\
\midrule
\multicolumn{4}{l}{\textit{Thresholding and basis selection}} \\
Classical DWT \cite{Grobbelaar2022, Donoho1995} & All (baseline) & T3 (fast) & Weak T1, T2 \\
SpcShrink \cite{bayer2019iterative} & S4 & T4 (no reference); adaptive threshold & -- \\
ACF-based threshold \cite{Yu2024} & S1 & T3 (real-time design); T2 (real noise types) & -- \\
IF-LWT \cite{Malik2023} & S1 & T3 (efficient) & T2 (PLI/BW only) \\

Optimal wavelet selection \cite{sahoo2024optimal} & None yet & T4 (automated basis selection) & Not validated on ECG/EEG \\
\addlinespace
\multicolumn{4}{l}{\textit{Adaptive and empirical transforms}} \\
EWT \cite{Elouaham2024, Zhao2024, Nayak2024} & S1, S2, S4 & T1 (adaptive basis); T2; T4 & -- \\
MSADW \cite{Daqrouq2025} & Exploratory & -- & Real-time use not demonstrated \\
\addlinespace
\multicolumn{4}{l}{\textit{Stationary and hybrid frameworks}} \\
SWT \cite{Kumar2021, Madan2022, Raggi2025} & S1, S4 & T1 (shift-invariant); T2 & Higher cost than DWT \\
WQN, single-channel \cite{Dora2022, Dora21} & S2 & T3 (designed for online use); T5 & Needs a clean reference interval \\
Classical wavelet hybrids \cite{Singh2017, Pal2024, Ranjan2022} & S3, S4 & T1 & T3 varies with the combination \\
VMD--wavelet \cite{Kozhamkulova2024} & S4 & T1 (adaptive); T2 & -- \\
EMD--wavelet \cite{Sraitih2021, Yue2023, Bing2024} & S4 & T1 & Mode mixing; high T3 cost \\
\addlinespace
\multicolumn{4}{l}{\textit{Metaheuristic optimization}} \\
ECG \cite{Azzouz2024, Chen2025, Alyasseri2018}; EEG \cite{Phadikar2022, Alyasseri2020} & S4 & Automated parameter tuning & Tuned against a reference; high T3 cost \\
\bottomrule
\end{tabularx}
\end{table*}

Table~\ref{tab:wavelet_scenario_mapping} maps each wavelet method to its candidate scenario and trade-off profile. The field has moved from fixed thresholding toward adaptive, shift-invariant, and optimized frameworks meant to balance noise suppression with feature preservation, although feature-level evidence remains scarce. Low-complexity methods (SWT, IF-LWT, real-time thresholds \cite{Yu2024}) suit ambulatory ECG, adaptive single-channel correction (WQN, EWT) suits ICU EEG, and the costlier optimized and decomposition hybrids suit offline analysis.

\section{Learning-Based Denoising Architectures}
\label{sec:learning_based}

Manual parameter selection, fixed bases, and simplified noise assumptions limit classical and wavelet methods, motivating networks that learn denoising mappings from data. Training may need paired, simulated, or pseudo-clean targets, but inference uses only the noisy signal, which suits complex, non-stationary artifacts if the training data match the deployment setting \cite{raj2025comprehensive, Vin10, Chiang2019}. This section covers CNN, generative, and Transformer methods; hybrids follow in Section~\ref{sec:hybrid_dl}.

\subsection{Convolutional Neural Network-Based Methods} \label{subsec:cnn_methods}

CNNs learn hierarchical representations from raw time series: stacked one-dimensional convolutions with shared kernels give translation-invariant feature detection and map the noisy input to a clean estimate \cite{Arsene2019, Chiang2019}. Training usually minimizes MSE, increasingly with spectral or frequency-weighted terms because pointwise error can underweight low-amplitude clinical features \cite{Che24b, Wan25f}. CNNs generalize across the noise types seen in training (T2) and can target task-specific objectives (T7), but need paired data (T4) and vary widely in cost (T3).

Arsene et al. \cite{Arsene2019} found a CNN more accurate than an LSTM for ECG, while a wavelet method did better on random than on heavy or drifting noise, so results depend on the noise model. Fully convolutional models removed fully connected bottlenecks: Chiang et al. dropped pooling to keep input and output aligned \cite{Chiang2019}, DeepFilter targets baseline wander \cite{Romero2021}, and channel-wise pooling with 1D pixel shuffle shrank electrode-motion autoencoders to 55.5k parameters \cite{Jhang2022}. An armband study assessed R-peak detection after encoder–decoder denoising \cite{Rel20}, going beyond RMSE or SNR.

On EEG, a 1D CNN removed myogenic artifacts on EEGdenoiseNet \cite{Zha20b}, and CLEEGN's lightweight spatiotemporal encoder–decoder targets subject-independent multichannel EEG, evaluated on reconstruction error and downstream BCI features \cite{Lai22}; generalization depends on how diverse the training artifacts, subjects, and brain states are (T2, T6). DW-CNN \cite{Jin2024} replaces pooling with DWT decomposition and inverse-DWT upsampling, so the network processes approximation and detail subbands separately, and wavelet layers in a CNN likewise learn per-band transformations for portable ECG \cite{Terada2025}. Both target morphology (T1) across noise types (T2) at added cost (T3), but were evaluated with RMSE- and SNR-type metrics.

\subsection{Autoencoder, GAN, and Diffusion-Based Methods}
\label{subsec:generative_methods}

\begin{figure}[!t]
    \centering
    \includegraphics[width=\columnwidth]{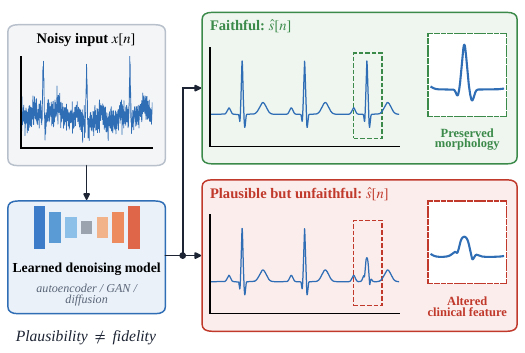}
    \caption{Distinction between faithful and plausible-but-unfaithful denoising: a learned model may suppress noise while preserving clinically relevant morphology, or may produce a physiologically plausible reconstruction that alters an important signal feature.}
    \label{fig:plausibility_fidelity}
\end{figure}

Pointwise losses give outputs close to the target on average, yet a waveform with correct RMS error may still have smoothed QRS peaks, attenuated spikes, or distorted spectral power. Generative models instead learn the structure of clean signals: denoising autoencoders through compact representations, GANs through an adversarial prior, and diffusion models through conditional distributions from which clean signals are sampled. The inverse risk is a plausible but unfaithful reconstruction, such as a normal QRS where pathology exists or a clean background replacing a seizure pattern (Fig.~\ref{fig:plausibility_fidelity}), so generative denoising must be judged on morphology, spectrum, and task, not SNR or MSE alone \cite{Bro22, Car23}. Most of these models need paired or pseudo-clean data (T4), are computationally expensive (T3), and raise interpretability concerns (T8).

The denoising autoencoder (DAE) corrupts a clean signal and learns to reconstruct it, so the corruption process is the key design choice. Its objective is
\begin{equation}
\mathcal{L}_{\mathrm{DAE}}(\theta) = \mathbb{E}_{s, \mathcal{C}} \left[\left\|f_{\theta}(\mathcal{C}(s)) - s\right\|_p^p\right], \qquad p \in \{1,2\}
\end{equation}
so the model learns to undo the corruption $\mathcal{C}$ seen in training \cite{Vin10}; if deployment noise differs, the output may look clean yet lack diagnostic structure. DWT- and DCT-domain DAEs improved SNR by about 25~dB from $-6$~dB for electrode motion with only 56,841 parameters, because the transform separated artifact and signal with fewer parameters \cite{She22}, and gated skip connections control which features reach the decoder \cite{Sha25}. DAEs are efficient (T3), but their morphology preservation (T1) depends on the loss and has mostly been assessed with signal-level metrics; a lightweight dual-pathway EEG autoencoder scored well on RRMSE but less well on the correlation coefficient \cite{Xio24}. This motivates losses that add frequency-domain and morphology terms, such as R-peak timing, QRS width, QT interval, or EEG band power.

GANs add a discriminator that penalizes reconstructions identified as synthetic \cite{Goo14}:
\begin{equation}
\min_G \max_D \, \mathbb{E}_{s \sim p_{\mathrm{data}}}[\log D(s)] + \mathbb{E}_{x \sim p_{\mathrm{noisy}}}[\log(1 - D(G(x)))]
\end{equation}
This counters autoencoder over-smoothing but lets the generator trade fidelity for plausibility. In EEG, a least-squares GAN moved band-power ratios toward clean values, yet a classifier trained on its output did not reach clean-data accuracy \cite{Bro22}. Without paired data, BCGGAN treated ballistocardiogram removal in simultaneous EEG-fMRI as unpaired translation and checked that the eyes-open/eyes-closed alpha-band effect survived, a stronger test than SNR, though cycle-consistent translation can still be biologically wrong when artifact and neural activity are correlated \cite{Lin20}. GAN morphology gains are rarely verified at the feature level, training is expensive (T3), and adversarial priors are hard to interpret (T8); GANs suit offline analysis, and ICU EEG once feature-level validation exists, and work best inside a constrained objective with data consistency, explicit feature losses, and downstream evaluation \cite{Bro22}.

Diffusion models learn to reverse a gradual corruption process, training with
\begin{equation}
\mathcal{L}_{\mathrm{diff}} = \mathbb{E}_{s_0, t, \epsilon} \left[ \left\|\epsilon - \epsilon_{\theta}(s_t, t, y)\right\|_2^2 \right]
\end{equation}
where $y$ is the observed signal used as a condition \cite{Ho20}. Training is stable, and repeated sampling expresses uncertainty that a single deterministic output cannot. DeScoD-ECG \cite{Li22b} improved at least 20\% over the strongest baseline in SSD, MAD, PRD, and cosine similarity on the QT Database with MIT-BIH Noise Stress Test noise \cite{Moo92}, and D4PM \cite{Sha25b} models clean EEG and artifact in separate branches for unified EOG, EMG, and ECG-artifact removal. Both report distance metrics, so morphology preservation (T1) and task utility (T7) remain largely untested at the feature or task level, and a prior learned from healthy data may treat pathological morphology as implausible (T8). Cost is the main barrier: a 20-s record took 0.68~s with one shot and 7.14~s with ten on a laptop GPU \cite{Li22b}, against sub-millisecond inference for lightweight autoencoders \cite{She22}, confining diffusion models to offline analysis (T3).

Dual-domain networks process temporal and transform-domain representations together \cite{She22, Xio24}, because time-domain fidelity alone may miss oscillatory EEG activity and spectral similarity alone may miss transient ECG morphology; when the transform is learnable, it may fit dataset-specific frequency patterns, so these models need testing across subjects, devices, and noise spectra (T6).

In short, autoencoders are efficient but may over-smooth, GANs can sharpen morphology but may be inconsistent with the observation, diffusion models add a probabilistic prior and uncertainty at high sampling cost, and dual-domain networks depend on the transform. The safeguards are R-peak timing, QRS and QT intervals, ST morphology, and rhythm classification for ECG, and spectral power, event-related responses, connectivity, and BCI performance for EEG: a reconstruction is useful only if it stays consistent with the recording and preserves the features behind the intended clinical decision \cite{Bro22, Car23}.

\begin{table*}[hpt]
\centering
\caption{Assessment of deep learning methods for biomedical signal denoising}
\label{tab:dl_methods_summary}
\small
\renewcommand{\arraystretch}{1.2}
\begin{tabularx}{\textwidth}{>{\raggedright\arraybackslash}p{0.10\textwidth} >{\raggedright\arraybackslash}p{0.14\textwidth} >{\raggedright\arraybackslash}p{0.15\textwidth} >{\raggedright\arraybackslash}p{0.12\textwidth} >{\raggedright\arraybackslash}p{0.12\textwidth} X}
\toprule
Category & Representative Methods & Key Insight & Best-Suited Scenario & Primary Trade-off & Recommendation \\
\midrule
CNNs & Early CNN \cite{Arsene2019, Chiang2019, Zha20b} & Deep learning generalizes across noise types better than classical methods & Offline Analysis & T2 (generalization) vs. T4 (data) & Recommended for initial benchmarking; not for clinical deployment without task validation \\
\cline{2-6}
 & DW-CNN \cite{Jin2024}; Wavelet Integrated CNN \cite{Terada2025} & Wavelet-based pooling preserves morphology while denoising & Ambulatory ECG & T1 (morphology) vs. T3 (compute) & Strong candidate for wearable ECG; validate on motion artifacts \\
\cline{2-6}
 & CLEEGN \cite{Lai22}; 1D CNN \cite{Zha20b} & Lightweight spatiotemporal architecture for subject-independent EEG & ICU EEG, Sleep Studies & T2 (generalization) vs. T6 (robustness) & Suitable for BCI applications; test on out-of-distribution subjects \\
\midrule
Autoencoder / GAN / Diffusion & DAE \cite{Vin10, She22, Sha25, Xio24} & Transform-domain preprocessing reduces parameter count while preserving features & Offline Analysis & T1 (morphology) vs. T3 (efficiency) & Good baseline; use with morphology-specific loss functions \\
\cline{2-6}
 & WGAN-GP \cite{Tibermacine2025}; GAN \cite{Bro22, Lin20} & Adversarial prior improves morphology but may hallucinate & ICU EEG, Offline Analysis & T1 (morphology) vs. T8 (hallucination risk) & Use with caution; validate with expert review; not for real-time \\
\cline{2-6}
 & DeScoD-ECG \cite{Li22b}; Diffusion prior \cite{Car23} & Diffusion models provide uncertainty estimates through repeated sampling & Offline Analysis & T1 (fidelity) vs. T3 (computational cost) & Promising for high-fidelity offline reconstruction; computational cost limits deployment \\
\cline{2-6}
 & D4PM \cite{Sha25b} & Dual-branch diffusion separates neural and artifact dynamics & Offline Analysis & T1 (morphology) vs. T8 (training distribution sensitivity) & Strong for EEG; validate on natural artifact mixtures \\
\midrule
Transformer / Attention & EEGDnet \cite{Pu21}; GCTNet \cite{Yin23}; ART \cite{Chu24} & Patch-based and hybrid attention enables non-local similarity modeling & ICU EEG, Offline Analysis & T1 (context) vs. T3 (compute) & Patch size selection critical; suitable for offline EEG analysis \\
\cline{2-6}
 & AT-AT \cite{Cho25}; LTDNet-EEG \cite{Hua24} & Selective and lightweight attention for real-time deployment & ICU EEG, Sleep Studies (real-time) & T3 (real-time) vs. T1 (morphology) & Suitable for wearable and real-time EEG; validate on diverse artifact types \\
\cline{2-6}
 & WNOTNet \cite{Jia25b}; Multi-head attention \cite{N24} & Wavelet neural operator + Transformer improves downstream task accuracy & Sleep Studies, ICU EEG & T1 (multiscale) vs. T3 (compute) & Excellent for sleep staging; validate on independent datasets \\
\cline{2-6}
 & APtrans-CNN \cite{Wan24}; TCDAE \cite{Che24b}; SwinDAE \cite{Che23b}; TF-TransUNet1D \cite{Wan25f}; CAE-SCA \cite{Ram25} & Bottleneck, multi-scale, and inter-lead attention for ECG & Ambulatory ECG, Offline Analysis & T1 (morphology) vs. T3 (compute) & Suitable for ECG with optimization; residual drift and spectral distortion remain concerns \\
\bottomrule
\end{tabularx}
\end{table*}

\subsection{Transformer and Attention-Based Methods}
\label{subsec:transformer_methods}

CNNs see local structure (a QRS complex, a spike, a spindle), whereas clinical interpretation often depends on distant events, such as a premature beat after a long pause, a seizure pattern evolving over seconds, or an eye blink spreading across channels. Self-attention relates distant samples or patches \cite{Vas17} but scales quadratically with sequence length, so much of the literature concerns making it efficient. The scaled dot-product attention operation is
\begin{equation}
\operatorname{Attention}(Q,K,V) = \operatorname{softmax}\left(\frac{QK^{\top}}{\sqrt{d_k}}\right)V
\label{eq:attention}
\end{equation}
where $Q$, $K$, and $V$ are learned projections; multiple heads can attend to temporal, spectral, inter-lead, or inter-channel relationships. Attention can benefit task utility (T7) and generalization (T2) but is computationally expensive (T3), needs large datasets (T4), and lacks interpretability (T8).

Ocular and muscle artifacts can span long stretches and many channels \cite{Croft2000}. EEGDnet models non-local similarity across 2D patches of EEG epochs, with patch size trading local structure against overfitting \cite{Pu21}, and GCTNet's parallel CNN and Transformer paths show that local and global representations are complementary \cite{Yin23}. The Artifact Removal Transformer (ART) is evaluated through source localization, SSVEP and P300 preservation, and motor-imagery classification, a stronger protocol than MSE or SNR (T7), though only as reliable as its ICA-derived pseudo-clean targets \cite{Chu24}. WNOTNet, a wavelet neural operator with a Transformer, improved sleep staging, driver-fatigue detection, and emotion recognition, gains that may depend on task-specific training \cite{Jia25b}. For efficiency, AT-AT applies a Transformer only where reconstruction is uncertain, cutting model size by over 90\%, but was tested only on EMG artifacts in EEGdenoiseNet \cite{Cho25}; onEEGwaveLAD, a non-attention online method combining wavelet coefficients with isolation forests, has been shown only for eye blinks in 30 participants \cite{Longo2025}.

For ECG, a beat's meaning depends on its neighbors. A Transformer at the CNN bottleneck adds global context while convolutions model local morphology, improving SNR and downstream arrhythmia classification \cite{Wan24}. A Transformer-based denoising autoencoder trained on the QT Database with NSTDB noise \cite{Moo92} and tested externally on Icentia11k cut false-positive R-peak detections by 55\% \cite{Che24b}, and an added FFT-magnitude loss exposes spectral distortion that pointwise error hides \cite{Wan25f}. For edge deployment, shifted local windows reduce attention cost \cite{Che23b}, and LSTM-based attention on skip connections ran on a Raspberry Pi~5 \cite{Ram25}.

Three principles recur: context matters; hybrid CNN–Transformer architectures are often reported to outperform pure attention or pure CNN \cite{Yin23, Wan24}; and task-level evaluation is stronger evidence than waveform error \cite{Chu24, Jia25b}. Attention is justified where long-range dependencies are critical, but until validated under natural noise, pathological morphology, and distribution shift, attention-based denoisers remain conditional reconstruction models rather than universal filters.

\subsection{Summary and Perspective on Deep Learning Methods}\label{subsec:dl_summary}

Table~\ref{tab:dl_methods_summary} summarizes the methods. CNNs are the most mature and deployable, with DW-CNN \cite{Jin2024} and CLEEGN \cite{Lai22} as candidates for wearable ECG and subject-independent EEG. Generative methods can sharpen morphology, though this is rarely confirmed at the feature level: GANs risk hallucination \cite{Bro22} and diffusion models are impractical in real time \cite{Li22b, Car23}, so both suit offline analysis with expert review. Attention helps most with extended EEG artifacts \cite{Pu21, Yin23} and inter-beat ECG relationships \cite{Wan24}, though matched comparisons are scarce, and task-level evaluation, as in ART \cite{Chu24} and WNOTNet \cite{Jia25b}, gives the strongest evidence. Efficiency remains the barrier: of the methods in Table~\ref{tab:dl_methods_summary}, only CAE-SCA reports embedded inference \cite{Ram25}, while lightweight autoencoders \cite{She22, Jhang2022}, AT-AT \cite{Cho25}, and onEEGwaveLAD \cite{Longo2025} make deployment plausible. Scenario-specific recommendations are in Table~\ref{tab:unified_decision_matrix}.

\section{Decomposition- and Transform-Guided Hybrid Frameworks}
\label{sec:hybrid_dl}

Hybrid methods pair a learned or adaptive model with an explicit signal-processing stage such as wavelets, empirical or variational mode decomposition, adaptive filtering, or blind source separation. The analytical stage exposes interpretable temporal, spectral, or source structure while the learned stage estimates nonlinear mappings, artifact masks, or reconstruction parameters, often improving robustness at the price of choices about decomposition order, mode selection, thresholds, and calibration. Selectivity matters: because artifacts share frequency bands with clinically meaningful activity, removing a whole mode can do more harm than attenuating the artifact within it.

\begin{figure}[!t]
    \centering
    \includegraphics[width=\columnwidth]{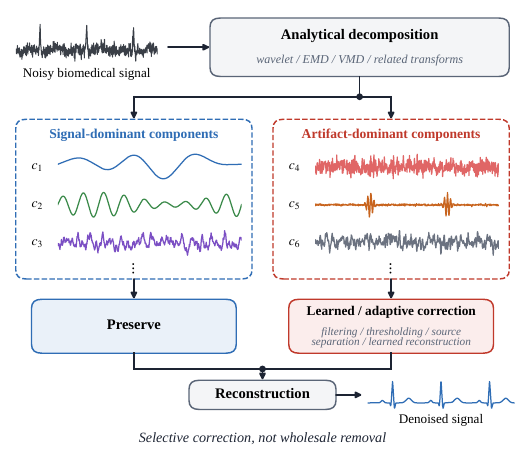}
    \caption{Selective decomposition-based hybrid denoising: signal-dominant components are preserved, while artifact-dominant components receive learned or adaptive correction before reconstruction.}
    \label{fig:selective_hybrid_framework}
\end{figure}

The literature falls into three overlapping families, covered below; wavelet–classical-filter combinations are covered in Section~\ref{sec:wavelet}. Fig.~\ref{fig:selective_hybrid_framework} illustrates the selective strategy.

\subsection{Decomposition Hybrids for ECG and EEG}

For ECG, data-adaptive modes receive different corrections: EMD first removes baseline drift, and a VMD whose mode number and penalty factor are tuned by particle swarm optimization then separates the remaining noise \cite{LiC2022VMD}. Mode number, stopping criterion, penalty parameter, and threshold rule all change the result, decomposition is slow for long recordings, and adaptive filters need time to converge. These methods give explicit control over which components are kept (T1), though feature-level evaluation is rare, at a cost that depends on the decomposition (T3).

EEG is harder because ocular, muscular, and cardiac artifacts overlap neural bands, so hybrids add source separation and correct rather than reject contaminated components. CiSSA followed by DWT targets EOG-related low-frequency content while keeping other low-frequency EEG \cite{Yed23}, VMD modes feed AMICA or AMUSE \cite{Mas24}, and MEMD with ASR matched ASR on semi-synthetic data and did better for ocular artifacts with two sensors and on one participant's low-density EEG, at a cost that grows with sensor count \cite{Arp23}. VMD has also been paired with the stationary wavelet transform and CCA for muscle artifacts \cite{Raj25c}, but such hybrids often rely on semi-synthetic mixtures and fixed thresholds that may not transfer across subjects or devices.

\subsection{Transform-Domain Deep Learning}

Here the network predicts clean coefficients, noise masks, or fused temporal–spectral features, usually trained with a loss that combines time-domain, coefficient, and spectral-magnitude terms. Transformer-encoder autoencoders combine gated temporal convolutions with frequency-weighted losses \cite{Che24b}, and wavelet-integrated CNNs keep low- and high-frequency feature maps \cite{Jin2024, Terada2025}. TFCDiff, which diffuses in a DCT representation, extends this to generative models at slower sampling \cite{Li25}, and WNOTNet improved sleep, fatigue, and emotion tasks \cite{Jia25b}, though its benefit should be separated from model capacity. These methods show task-level gains (T7), but their morphology preservation (T1) has mostly been assessed with signal metrics, at added cost (T3).

\subsection{Self-Supervised and Task-Aware Hybrids}

Self-supervised methods build the prediction problem from the recording itself: Liu et al. estimate Gaussian noise parameters from the ECG TP interval and train a U-shaped autoencoder on noise simulated from them \cite{Liu24e}, Rao et al. split a noisy EEG segment into two sub-signals with independent noise for Noise2Noise training \cite{Rao26}, and LSTEEG trains on ICLabel-derived pseudo-clean targets and inherits their biases \cite{Aqu25}. Without clean references, rare physiology may be mistaken for artifact, and a generative prior may yield a smooth ECG that hides an arrhythmic or ischemic feature \cite{Li25}; task-aware checks such as event-related activity preservation test whether the retained signal is still useful (T7) \cite{Arp23}.

Overall, decomposition is safest when selective, the strongest systems give detection, decomposition, artifact estimation, correction, and reconstruction distinct roles, and analytical structure is a useful prior under distribution shift and limited data, although fixed thresholds and transforms may fail on new devices or pathologies (T6). The costs are extra parameters, runtime, boundary artifacts, and error propagation between stages, so hybrids should be tested across subjects and datasets with realistic artifact mixtures, morphology-specific measures, downstream tasks, and latency reporting \cite{Mas24, Arp23, Che24b, Jin2024, Terada2025, Jia25b}, with the analytical stage ablated against a raw-domain baseline.

\section{Analysis and Discussion}
\label{comparison}

The preceding sections have reviewed classical, wavelet-based, deep learning, and hybrid denoising methods. This section synthesizes the findings into actionable guidance. Rather than ranking methods by SNR, we answer the question that matters most to practitioners: \textit{given my clinical scenario, which method should I choose, and why?}

The answer depends on how each method performs across the eight trade-offs (T1–T8) defined in Section~\ref{subsec:tradeoffs} and how those trade-offs map to the four clinical scenarios defined in Section~\ref{sec:clinical_scenarios}.

\begin{table*}[t]
\centering
\caption{Unified clinical decision matrix for biomedical signal denoising. ``Evidence'' summarizes what the cited studies actually evaluated.}
\label{tab:unified_decision_matrix}
\small
\renewcommand{\arraystretch}{1.4}
\begin{tabularx}{\textwidth}{>{\raggedright\arraybackslash}p{0.11\textwidth} >{\raggedright\arraybackslash}p{0.12\textwidth} >{\raggedright\arraybackslash}p{0.22\textwidth} >{\raggedright\arraybackslash}p{0.21\textwidth} X}
\toprule
\rowcolor{gray!20}
\textbf{Scenario} & \textbf{Top Priority Trade-offs} & \textbf{Candidate Methods} & \textbf{Evidence in the Cited Studies} & \textbf{Key Limitation \& Validation Need} \\
\midrule
\rowcolor{gray!8}
\textbf{Ambulatory ECG} & T3 (real-time), T2 (generalization), T4 (unsupervised) & \textit{Classical:} adaptive filtering \cite{Thakor1991}\newline \textit{Wavelet:} \textsc{SWT} \cite{Kumar2021, Raggi2025}; real-time ACF threshold \cite{Yu2024}; \textsc{IF-LWT} \cite{Malik2023}\newline \textit{Deep learning:} \textsc{CAE-SCA} \cite{Ram25}; \textsc{APtrans-CNN} \cite{Wan24}\newline \textit{Hybrid:} \textsc{DW-CNN} \cite{Jin2024} & Mostly MIT-BIH with NSTDB noise; dry-electrode SimEMG recordings \cite{Raggi2025}; Raspberry Pi~5 implementation \cite{Ram25} & Few studies report latency or energy; validate on PhysioNet/CinC 2017 \cite{Cli17}, SimEMG \cite{Ata23}, and BUT QDB \cite{Nemcova2020BUTQDB}; report QRS sensitivity \cite{PanTompkins1985} and false-alarm rate \cite{Behar2013} \\
\midrule
\rowcolor{gray!8}
\textbf{ICU EEG Monitoring} & T1 (spike preservation), T5 (data retention), T8 (safety) & \textit{Classical:} quantitative artifact reduction \cite{Kul22b}; ICA with ICLabel \cite{PionTonachini2019}; ASR \cite{Mullen2015, Chang2020ASR}\newline \textit{Wavelet:} \textsc{WQN} \cite{Dora2022, Dora21}\newline \textit{Deep learning (offline review):} \textsc{ART} \cite{Chu24}; \textsc{GCTNet} \cite{Yin23} & Only \cite{Kul22b} was tested on critically ill patients; WQN on an anesthesia recording; ART and GCTNet on BCI or semi-synthetic EEG & Validate on the TUH EEG Corpus \cite{Obe16} and TUH Artifact Corpus \cite{Hamid2020TUAR}; report spike detection against IED criteria \cite{Kural2020} and inter-rater agreement; always provide a raw-denoised comparison \cite{Ganguly2022} \\
\midrule
\rowcolor{gray!8}
\textbf{Sleep Studies} & T1 (spindle/transient preservation), T4 (unsupervised), T5 (data retention) & \textit{Wavelet:} cardiac-artifact removal for sleep EEG \cite{Ranjan2022}\newline \textit{Deep learning:} \textsc{CLEEGN} \cite{Lai22}\newline \textit{Hybrid:} SOBI-WT \cite{Zhu22b}; \textsc{WNOTNet} \cite{Jia25b} & SOBI-WT on MASS, Sleep-EDF, and a clinical cohort \cite{Zhu22b}; WNOTNet sleep staging on MIT-BIH polysomnographic data; CLEEGN on BCI data & Validate on Sleep-EDF \cite{Kemp2000, Fau19} and ISRUC-Sleep \cite{Sat24}; report sleep-staging accuracy \cite{Zhu22b, Jia25b} and spindle/arousal detection \\
\midrule
\rowcolor{gray!8}
\textbf{Offline Diagnostic Analysis} & T1 (morphology), T6 (robustness), T7 (task accuracy) & \textit{Wavelet:} \textsc{PSO-WT} \cite{Azzouz2024}; \textsc{VMD-Wavelet} \cite{Kozhamkulova2024}; \textsc{STWaTV} \cite{Madan2022}\newline \textit{Deep learning:} \textsc{DeScoD-ECG} \cite{Li22b}; diffusion prior \cite{Car23}\newline \textit{Hybrid:} \textsc{TFCDiff} \cite{Li25} & QT Database with NSTDB noise \cite{Li22b}; external SimEMG test \cite{Li25}; MIT-BIH (PSO-WT) & Validate across datasets (MIT-BIH \cite{Moo01}, PTB-XL \cite{Wag20}); include expert review \cite{Mck24}; report task-level metrics (arrhythmia classification \cite{Pal2024}, ERP preservation) \\
\bottomrule
\end{tabularx}
\end{table*}

\begin{figure*}[t]
    \centering
    \includegraphics[width=0.75\textwidth]{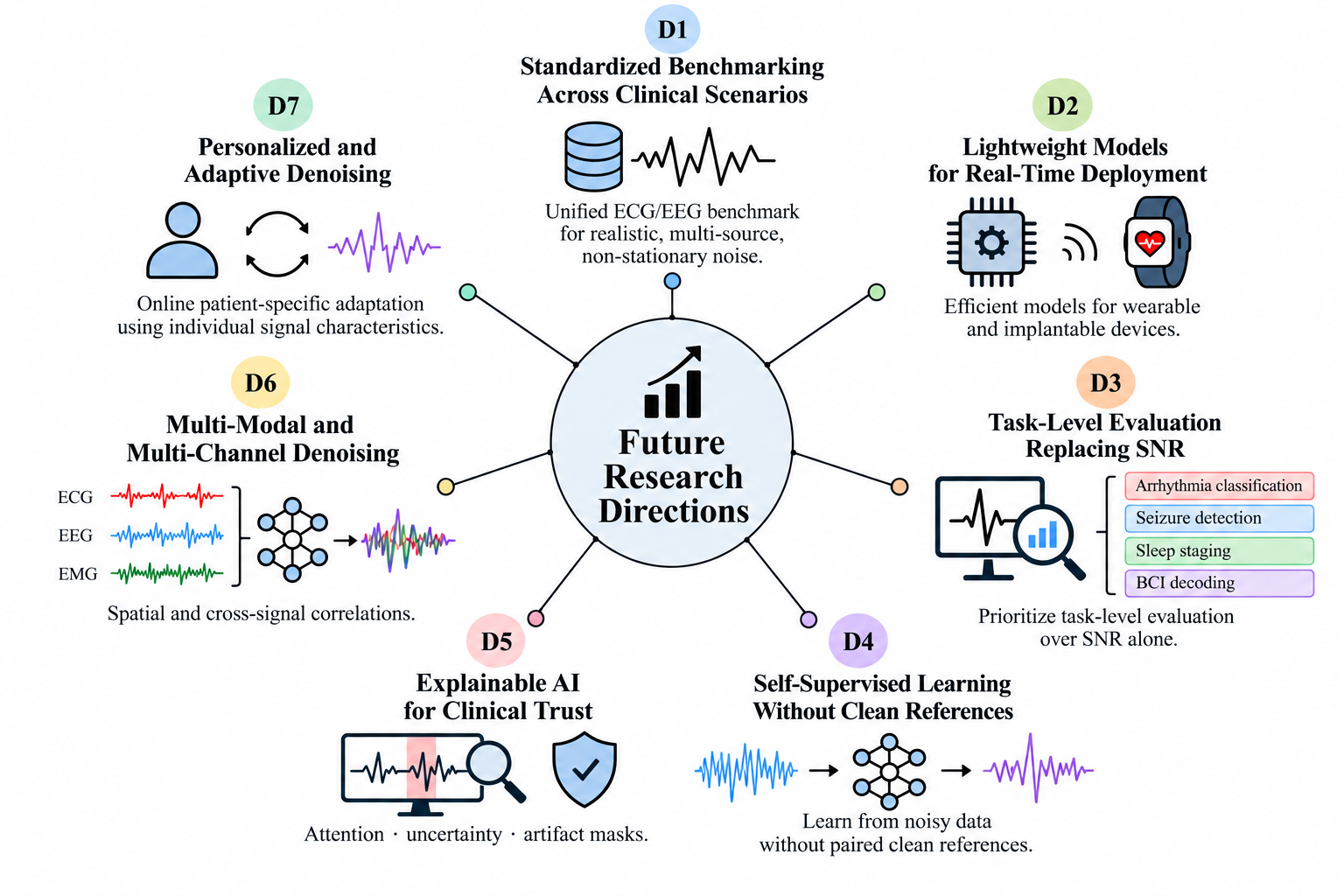}
    \caption{Seven future research directions for biomedical signal denoising.}
    \label{fig:future_research_directions}
\end{figure*}

\subsection{Critical Assessment by Method Family}

\paragraph{Classical Wavelet Methods.}
These methods are computationally efficient and mathematically transparent, making them attractive as low-cost baselines and for real-time processing on constrained hardware. However, their static threshold assumption fails on non-stationary signals. They perform well on additive white Gaussian noise but struggle with muscle artifacts, electrode motion, and baseline wander—the most clinically prevalent noise types \cite{Chatterjee2020}. Hard thresholding introduces discontinuities that distort QRS morphology; soft thresholding reduces peak heights \cite{Elouaham2024}. From the trade-off framework, they excel at computational efficiency (T3) but fail on morphology preservation (T1), generalization (T2), and real-world robustness (T6). They are therefore best used as baselines, or where noise is predominantly stationary.

\paragraph{Adaptive and Hybrid Wavelet Methods.}
Methods such as SWT, EWT, WQN, and PSO-WT relax the fixed-parameter assumption of classical thresholding. The SWT reduces pseudo-Gibbs artifacts at QRS boundaries through shift invariance \cite{Kumar2021}, and SWT-domain total-variation denoising reported output SNRs between 13.23 and 53.61~dB across noise types \cite{Madan2022}. PSO-WT reached 27.47~dB output SNR from a 10~dB input for 60~Hz power-line interference \cite{Azzouz2024}, and the VMD-DFA-WPT decomposition--wavelet hybrid improved SNR by 4.14~dB with a CC of 0.82 for EEG muscle artifact removal \cite{Kaur2021}. These figures come from different datasets and noise protocols and are not directly comparable. From the trade-off framework, these methods balance morphology preservation (T1) with moderate computational cost (T3), although feature-level evidence is rarely reported. WQN \cite{Dora2022} specifically targets online single-channel correction (T3) and data retention (T5). Their common limitation is parameter dependence: performance degrades when noise and signal overlap in frequency, and selected parameters may not generalize across patients or recording conditions \cite{sahoo2024optimal}. These methods are candidates for ambulatory ECG (SWT and low-complexity adaptive thresholds \cite{Yu2024}), ICU EEG monitoring (WQN, EWT), and offline analysis (PSO-WT and decomposition--wavelet hybrids).

\paragraph{Deep Learning Methods.}
Across individual studies, CNNs, autoencoders, GANs, and diffusion models are frequently reported to outperform classical and wavelet baselines, particularly at low input SNR; however, few studies compare these families under matched data and noise conditions. Representative results include an SNR improvement of 5.99~dB for DW-CNN on real ECG \cite{Jin2024}, at least 20\% improvement over the strongest baseline on four distance metrics for DeScoD-ECG \cite{Li22b}, and an average output SNR of 13.03~dB for WGAN-GP on motor-imagery EEG \cite{Tibermacine2025, Schalk2004}. From the trade-off framework, deep learning methods can generalize across noise types (T2) and support task-specific objectives (T7) when properly trained, but they introduce three limitations that restrict clinical deployment. First, most require paired or pseudo-clean training data (T4)—a requirement difficult to satisfy in clinical settings where clean reference signals are unavailable \cite{raj2025comprehensive}. Second, their computational cost often makes real-time deployment challenging (T3), and few studies report latency. Third, models trained to minimize pointwise error offer no guarantee that subtle diagnostic features are preserved, and feature-level evaluation remains rare (T1). Generative methods (GANs, diffusion) can sharpen waveforms but require careful validation to prevent hallucination (T8) \cite{Bro22}. Transformer-based methods capture long-range dependencies, which is relevant to ICU EEG and sleep studies \cite{Chu24, Jia25b}. Deep learning methods are currently best supported for offline diagnostic analysis and, with optimization, ambulatory ECG.

\paragraph{Hybrid Deep Learning Frameworks.}
Hybrid methods that combine wavelet decomposition with deep learning are the most active direction. The wavelet-integrated CNN remained effective at input SNRs as low as $-10$~dB \cite{Terada2025}, and WNOTNet improved downstream accuracy by 2.53\% for sleep staging, 7.88\% for driver-fatigue detection, and 11.82\% for emotion recognition \cite{Jia25b}. From the trade-off framework, hybrid methods aim to balance morphology preservation (T1) with generalization (T2) and task utility (T7), and the analytical stage can make reconstructions easier to audit (T8). However, they add architectural complexity and computational cost (T3), and their advantage over standalone models has rarely been tested under matched conditions. Candidate hybrids per scenario are DW-CNN and the wavelet-integrated CNN for ambulatory ECG, WNOTNet for sleep studies and offline ICU EEG review (with the dataset caveats in Table~\ref{tab:unified_decision_matrix}), and transform-domain diffusion hybrids such as TFCDiff \cite{Li25} for offline analysis.

Real-time feasibility (T3) is central to the ambulatory and bedside scenarios, yet few studies report the information needed to assess it. Among representative studies, parameter counts span almost two orders of magnitude, from tens of thousands for lightweight autoencoders \cite{She22, Jhang2022} to over a million for diffusion models \cite{Li22b}. Of these, only one reports inference on embedded hardware \cite{Ram25}, and none reports energy consumption. Deployment on microcontroller-class devices will additionally require quantization and optimized kernels \cite{Jacob2018, Lai2018CMSISNN}. Future studies should report parameter count, operations per second of signal, latency on the target hardware, and whether processing is causal.

Table~\ref{tab:unified_decision_matrix} integrates the four clinical scenarios, their priority trade-offs, candidate methods, the evidence behind them, and the main limitations into a single decision guide.

\section{Critical Insights for Practitioners}\label{sec:insights}

The following insights synthesize the evidence reviewed and guide method selection.

\paragraph*{I1: No universal winner}
No single method outperforms all others across noise types and signal conditions. Classical wavelet methods excel under Gaussian noise at moderate SNR but fail under non-stationary artifacts; deep learning methods excel under heavy, overlapping noise but need large datasets and risk distorting diagnostic features \cite{Chatterjee2020}. The best choice depends on the clinical scenario and the trade-offs that matter most.

\paragraph*{I2: Scenario determines method selection}
The four clinical scenarios impose distinct priority profiles (Table~\ref{tab:unified_decision_matrix}). Ambulatory ECG prioritizes real-time feasibility (T3), generalization (T2), and unsupervised adaptation (T4); morphology preservation (T1) is still required for QRS and rhythm features, but finer P-wave and ST analysis is usually confirmed offline. ICU EEG prioritizes spike preservation (T1), data retention (T5), and safety (T8). Sleep studies prioritize spindle preservation (T1), unsupervised operation (T4), and data retention (T5). Offline analysis prioritizes morphology preservation (T1), robustness (T6), and task accuracy (T7).

\paragraph*{I3: The SNR--morphology trade-off is fundamental}
The highest-SNR method does not necessarily preserve diagnostic features best. On EMG-contaminated ECG at input SNR below 4~dB, an adaptive wavelet filter improved SNR by 9.2~dB and kept 95.6\% correlation with the clean signal, yet its P-wave points correlated with the clean ones at only 0.36 \cite{Ata24b}; likewise, high-pass cut-offs shift the ST segment \cite{Schmid2017}, and overly narrow bandwidths impair recognition of left bundle branch block \cite{Zhao2026LBBB}. Overall noise suppression and fine morphological preservation are competing objectives (T1), most critical for ECG QRS morphology and EEG epileptiform spikes.

\paragraph*{I4: Hybrid designs are the most promising direction}
Methods that integrate wavelet or decomposition structure with deep learning are frequently reported to outperform standalone approaches, but few studies compare them under matched data, noise, and evaluation conditions. The wavelet constraint guides the network toward physiologically plausible reconstructions, reducing hallucinated features (T8) \cite{Terada2025, raj2025comprehensive}. Hybrids are therefore promising across all four scenarios, pending matched comparisons and feature-level validation.

\paragraph*{I5: Real-time deployment remains unsolved}
Despite strong laboratory results, most reviewed methods have not been validated in real-time clinical settings. Only a few, such as ASR \cite{Mullen2015}, WQN \cite{Dora2022, Dora21}, and onEEGwaveLAD \cite{Longo2025}, were designed for online use, and even these report limited latency data or narrow artifact coverage (T3). Lightweight models such as AT-AT \cite{Cho25} and compact autoencoders \cite{She22, Jhang2022} are promising but need further validation.

\paragraph*{I6: Standardized benchmarks are lacking}
Most methods were evaluated on MIT-BIH (ECG) and EEGdenoiseNet (EEG) with different noise-addition protocols, input SNR levels, and metrics, which makes direct comparison difficult. The lack of a unified multi-noise, multi-patient benchmark is the most critical open challenge (T6) \cite{Zha20, raj2025comprehensive}.

\paragraph*{I7: Task-level evaluation is essential}
SNR is not a surrogate for clinical utility. Pal et al. \cite{Pal2024} found that the same classifier reached 0.92 arrhythmia-classification accuracy on denoised ECG versus 0.80 on noisy ECG, and WNOTNet improved sleep-staging and emotion-recognition accuracy \cite{Jia25b}. Task-level evaluation (T7) is therefore the appropriate clinical metric.

\subsection{Practical Recommendations}

Based on the evidence reviewed (priorities per scenario are given in I2):

\begin{itemize}
\item \textbf{Ambulatory ECG:} Start from low-complexity baselines (adaptive filtering \cite{Thakor1991}, SWT \cite{Kumar2021}, or real-time wavelet thresholds \cite{Yu2024}) and consider lightweight learned models such as CAE-SCA \cite{Ram25} or DW-CNN \cite{Jin2024}. Validate on PhysioNet/CinC 2017, SimEMG, or BUT QDB \cite{Cli17, Ata23, Nemcova2020BUTQDB}.

\item \textbf{ICU EEG monitoring:} Use online methods such as ASR \cite{Mullen2015} or WQN \cite{Dora2022}, always reviewing output against the raw trace \cite{Ganguly2022}; reserve ART \cite{Chu24} and WNOTNet \cite{Jia25b} for offline review. Validate on the TUH EEG and TUH Artifact corpora \cite{Obe16, Hamid2020TUAR}.

\item \textbf{Sleep studies:} Use SOBI-WT \cite{Zhu22b} or WNOTNet \cite{Jia25b}, plus dedicated cardiac-artifact removal where ECG contamination dominates \cite{Ranjan2022}. Validate on Sleep-EDF or ISRUC-Sleep \cite{Kemp2000, Fau19, Sat24}.

\item \textbf{Offline diagnostic analysis:} Use DeScoD-ECG \cite{Li22b}, TFCDiff \cite{Li25}, or PSO-WT \cite{Azzouz2024}, with expert review and uncertainty estimates \cite{Mck24}.
\end{itemize}

\subsection{Limitations of This Review}
\label{subsec:limitations}

This review is a critical synthesis rather than a formal systematic review: it follows no PRISMA-style protocol and does not report the number of papers screened or included, and its reference list was supplemented by targeted searches, so some relevant work may be missed and selection reflects the authors' judgment. The four scenarios (S1--S4) are representative rather than exhaustive, since pediatric and fetal ECG, ambulatory EEG, and BCIs impose distinct requirements, and the eight trade-offs (T1--T8) are an organizing framework drawn from recurring themes in the literature, not a complete, mutually exclusive, or agreed set. Performance figures are quoted as reported by the original authors, whose datasets, noise protocols, input SNR levels, and metrics differ; no statistical pooling was attempted, so figures are indicative rather than directly comparable, and independent replication is rare while publication bias may favor positive results. Finally, the review reflects the literature at the time of writing in a fast-moving field and cites a few preprints (marked in the reference list) that have not been peer reviewed. Future systematic benchmarking and meta-analysis can refine this framework.

\section{Conclusion and Future Directions}
\label{sec:conclusion}

\subsection{Future Research Directions and Outstanding Questions}

The gaps identified in this review (I4--I7) translate into seven future directions, D1--D7 (Fig.~\ref{fig:future_research_directions}), framed as research questions in the Outstanding Questions box below. Progress on D2 will depend on compression, pruning, and quantization \cite{Han2016, Jacob2018} and microcontroller-class architectures \cite{Lai2018CMSISNN}; D4 on Noise2Noise, blind-spot, and contrastive pretraining \cite{Lehtinen2018, Krull2019, Batson2019, liu2023self}, which have begun to appear in EEG \cite{Rao26, SabaSadiya2021}; D5 on saliency, uncertainty estimation, and artifact masks \cite{Selvaraju2020, Gal2016, Jin2023}; and D7 on meta-learning and continual learning \cite{Finn2017, Kirkpatrick2017}.

\begin{figure}[!t]
\begin{oqbox}
\begin{itemize}[leftmargin=2.1em, labelsep=3pt, itemsep=2pt, topsep=1pt]
\item[\dtag{D1}] \textbf{Benchmarking:} Can a shared benchmark with real, non-additive ECG and EEG artifacts and mandatory feature-level metrics (ST deviation, QT error, spike detection) replace semi-synthetic noise addition, and does a wavelet or decomposition stage beat a capacity-matched standalone network under it?
\item[\dtag{D2}] \textbf{Real-time deployment:} How much accuracy can lightweight hybrid models retain within the latency, memory, and energy limits of wearable and bedside hardware?
\item[\dtag{D3}] \textbf{Task-level evaluation:} Does denoising change clinician decisions or patient outcomes, rather than only SNR or task accuracy?
\item[\dtag{D4}] \textbf{Self-supervision:} Can self-supervised denoisers match supervised ones without clean references or ICA-derived pseudo-clean targets?
\item[\dtag{D5}] \textbf{Explainability:} How can hallucinated or over-smoothed features be detected, and uncertainty communicated, when no clean reference exists?
\item[\dtag{D6}] \textbf{Multi-modal denoising:} Can multi-channel and multi-modal models exploit cross-signal correlations to outperform single-channel ones without losing safety?
\item[\dtag{D7}] \textbf{Personalization:} Can patient-adaptive models outperform population-level ones while preserving patient-specific patterns such as seizure morphology?
\end{itemize}
\end{oqbox}
\end{figure}

\subsection{Conclusion}

This review asked which denoising method suits a given clinical scenario and why. Organized around eight trade-offs (T1--T8) and four scenarios (S1--S4), the evidence shows that no single method wins everywhere: classical wavelets are efficient but fail on non-stationary artifacts, deep learning generalizes broadly but is costly and may distort diagnostic features, and hybrid wavelet--deep learning designs are the most promising yet lack matched comparisons (Table~\ref{tab:unified_decision_matrix}). Biomedical signal denoising has progressed from simple linear filters to sophisticated hybrid architectures, but the goal is clinical utility, not technical sophistication: the most elegant algorithm offers little value if it distorts a QRS complex, attenuates a spike, or cannot run at the bedside. The field must move from SNR to patient outcomes, from synthetic benchmarks to real-world validation, and from black-box models to interpretable systems. The future of biomedical denoising lies not in finding a single best method, but in matching the right method to the right patient, at the right time, with the right safeguards.

\bibliographystyle{IEEEtran}
\bibliography{references}

\end{document}